\documentclass{IEEEtran}
\usepackage{amsmath,amsfonts}
\usepackage{algorithmic}
\usepackage{algorithm}
\usepackage{array}
\usepackage[caption=false,font=normalsize,labelfont=sf,textfont=sf]{subfig}
\usepackage{textcomp}
\usepackage{stfloats}
\usepackage{url}
\usepackage{mathtools}
\usepackage{verbatim}
\usepackage{graphicx}
\usepackage{cite}
\usepackage[caption=false]{subfig}

\usepackage{pgfplots}
\pgfplotsset{compat=1.13}

\usepackage{bm}
\usepackage{pgfplotstable}
\usetikzlibrary{arrows.meta,positioning}
\usepackage{multicol,multirow}
\usepackage{tabularx}
\usepackage{booktabs}
\usepackage{threeparttable}

\definecolor{color1}{RGB}{0, 66, 157}
\definecolor{color2}{RGB}{170, 73, 148}
\definecolor{color3}{RGB}{236, 112, 119}
\definecolor{color4}{RGB}{253, 180, 47}
\usepgfplotslibrary{fillbetween}

\usepackage{glossaries}
\newacronym{do}{DO}{drop-off}
\newacronym{pu}{PU}{pick-up}
\newacronym{mcmc}{MCMC}{Markov Chain Monte Carlo}
\newacronym{ctmc}{CTMC}{Continuous-Time Markov Chain}
\newacronym{dtmc}{DTMC}{Discrete-Time Markov Chain}
\newacronym{pdf}{PDF}{Probability Density Function}
\newacronym{cdf}{CDF}{Cumulative Distribution Function}
\newacronym{ks}{KS}{Kolmogorov-Smirnov}
\usepackage{pifont}
\newcommand{\cmark}{\ding{51}}
\newcommand{\xmark}{\ding{55}}
\definecolor{limegreen}{RGB}{50,205,50}

\def \fwthree{0.3\textwidth}

\def \fwidth{0.96\columnwidth}
\def \fwhalf{0.48\columnwidth}
\def \fheight {0.6\columnwidth}

\begin{document}

\title{Modeling Demand Bursts for the Optimization of Bike Sharing System Rebalancing}

\author{Matteo Peri,~\IEEEmembership{Graduate Student Member,~IEEE,} Federico Chiariotti,~\IEEEmembership{Senior Member,~IEEE,} and Andrea Zanella,~\IEEEmembership{Senior Member,~IEEE}\thanks{The authors are with the Department of Information Engineering, University of Padova, via G. Gradenigo, 6B, 35131 Padua, Italy. Emails: matteo.peri.1@phd.unipd.it, federico.chiariotti@unipd.it, andrea.zanella@unipd.it}}

\markboth{Submitted for consideration to the IEEE Transactions on Intelligent Transportation Systems}{Peri \MakeLowercase{\textit{et al.}}: Queuing Models of Multi-Modal Commuting for the Optimization of Bike Sharing Systems}

\maketitle

\begin{abstract}
Accurate models of bike sharing demand are extremely important for their operation, as rebalancing represents the most significant operational cost for modern bike sharing systems. Most rebalancing algorithms in the literature rely on simple stochastic models based on the assumption that pick-ups and drop-offs follow independent Poisson processes, but demand bursts may occur due to multi-modal travel, leisure trips, commercial activities, or groups of users traveling together. These patterns may produce batches of closely spaced pick-ups or drop-offs, which are highly problematic for current rebalancing approaches.  In this work, we consider batch arrival models that characterize this process, statistically validating that they are a better match than legacy models for demand patterns for up to $7\%$ of New York City bike sharing stations through the Kolmogorov-Smirnov test, and that a more accurate modeling may yield much better estimates of the needed number of bikes, avoiding a $30\%$ inventory shortfall in one case study, reducing rebalancing costs by improving the foresightedness of the algorithms.
\end{abstract}

\begin{IEEEkeywords}
Transportation demand modeling and estimation, Micro-mobility and sharing mobility, Stochastic models, Multi-modal commuting
\end{IEEEkeywords}

\section{Introduction}
\IEEEPARstart{T}{he} 2025 edition of the Urban Mobility Report~\cite{tti2025report}, published yearly by the Texas A\&M Transportation Institute, highlights the rebound of traffic congestion in the United States to historic highs after the slump caused by the pandemic. At the same time, about $85\%$ of European passenger trips are by private car~\cite{eu2024trends}, and transport is the only sector in which European emissions are still over 1990 levels. Both the Urban Mobility Report's final recommendation and the European Union's plans for inclusive and sustainable mobility~\cite{eu2025sustainable} stress the need for multifaceted solutions to these problems: mass transit alone cannot replace private car trips, as it is designed to connect hubs and fixed stops along high-demand routes, not provide service to specific locations. The \emph{last mile} problem~\cite{tilahun2016transit} is a well-known issue preventing or slowing the shift towards sustainable transportation modes.

Bike sharing systems, and shared micromobility systems in general, represent a significant opportunity to avoid this issue~\cite{yin2024shared}: if properly designed, these systems can provide a more flexible and capillary service, complementing the backbone provided by mass transit, which can serve a higher volume of users over longer distances. The benefits of integrating mass transit and bike sharing systems have been observed in large cities such as Beijing~\cite{fan2019have} or Boston~\cite{romm2022differences}, but also in smaller cities and towns, which often lack dense public transportation infrastructure~\cite{adnan2019last}. However, the availability of the service  also shapes users' reliance on the service for routine trips, and thus their willingness to use it instead of more polluting alternatives. A recent survey of $1277$ people in Zurich identified access distance as a major factor in the decision to use shared micro-mobility~\cite{reck2022mode}, reporting a low willingness to walk more than $200$~m to find a bicycle, while in a ride-along study of Barcelona's Bicing system, eight of the $17$ participants had to walk to another station to pick up a bike, and some participants reported difficulty finding a free dock at the end of a trip~\cite{ROIGCOSTA2025104184}. 
Such disruptions make bike sharing less convenient, a factor known to influence demand~\cite{eren2020review}. Reliability also matters to commuters considering a shift from driving to more sustainable modes of travel~\cite{bhat2006impact}. 

The surrounding urban environment poses additional barriers to bike sharing~\cite{wolniak2025between}, which go beyond the nature of the service itself. The lack of safe cycling infrastructure disproportionately affects economically disadvantaged demographics~\cite{ermagun2023equity}, compounding existing iniquities in bike sharing system design~\cite{chrisnawati2025exploring}. Existing gender disparities in bike usage are also partially caused by this issue~\cite{aitbihiouali2022inclusive}, limiting the equity and viability of bike sharing.
In addition to these systemic issues, demand for bikes varies over the course of the day and across the week. For example, a recent study in Shanghai observed distinct morning and evening peaks in dockless bike sharing trips on weekdays, while weekend trip volumes were lower and showed no clear peaks~\cite{zhang2024understanding}. This pattern is common across cities on different continents, and is a major factor in service availability: if this variability is not properly managed, riders may have to look for another station to pick up or return a bike, adding time and uncertainty to their trips.

The \emph{rebalancing problem}~\cite{vallez2021challenges}, i.e., the search for a cost-effective strategy to reposition bikes during the day to preserve service availability, has been the subject of intense study. 
One of the key elements of rebalancing algorithms is the determination of the necessary supply level at a station or in a given area (for dockless systems), which is then used to determine the rebalancing trucks' routes~\cite{dell2014bike}, and may be adjusted based on a cost-benefit analysis. This initial determination relies on future demand models, which are based on historical data and trends. The most common approach, adopted by currently implemented rebalancing schemes and used by even very recent optimization frameworks~\cite{zhao2026demand}, as highlighted by a recent survey~\cite{ding2026systematic} of the rebalancing literature, is to consider the expected imbalance~\cite{o2015data}, adding a safety margin to account for fluctuations or assuming that the demand will be  relatively stable over a short time~\cite{li2024dynamic,liang2024dynamic}. However, these strategies may be vulnerable to stochastic fluctuations and clusters of subsequent departures, which deplete the reserve of available bikes much faster than the average rate would imply. More recent works have considered the moments of the demand distribution~\cite{chen2024optimizing} to manage these fluctuations, but still rely on upper bounds and wide safety margins that increase operational costs.

This has led to several works explicitly modeling stochastic demand patterns~\cite{dell2018bike}, whose consideration can mitigate the cost-reliability trade-off.
An accurate stochastic model is essential to understand the underlying patterns of bike usage and to inform the development of effective models for predicting service availability and optimizing system operations. Most stochastic demand models in the literature consider the arrival and departure process as a Markov-modulated birth-death process, i.e., an $M/M/1$ queue with a time-varying rate (which represents the daily and weekly traffic demand cycles). This model allows the use of Poisson processes to model the arrivals and departures. In order to further simplify the demand model, the Skellam distribution~\cite{Skellam1946} can then be used as an approximation of the expected number of remaining bikes after a given time, and most existing works on stochastic rebalancing~\cite{chiariotti2018dynamic,seo2022rebalancing,liu2021excess} adopt this approach. However, the accuracy of the Skellam distribution to monitor birth-death processes over time has recently been questioned~\cite{negahban2025note}, and continuous availability requires exactly this type of monitoring. Additionally, the Poisson model has been shown to be valid over large aggregated datasets, but to the best of our knowledge, it has not been extensively validated at the individual station level.

Additionally, most studies in the literature do not have access to historical records of the inventory levels of most bike sharing systems, which only release data on successful user trips: this leads to a \emph{censoring problem} when using such records to estimate demand, as failed trips due to vehicle unavailability are hidden. This issue is shared by most works in the literature, as estimating unmet demand is very difficult, and censoring in one location also affects nearby stations, as some users are willing to walk some distance to reach the closest available bike~\cite{cui2023competition,wang2023demand}. While some works in the literature consider the effect of censoring on parameter estimation~\cite{albinski2018performance,huttel2022modeling} and rebalancing~\cite{xie2023censored}, they require full knowledge of the inventory level of each station, i.e., how many bikes are available, or at least an explicit identification of the censoring periods, which is not possible in most public datasets. Demand estimation under censoring without this explicit knowledge is more difficult: while some recent works use \gls{mcmc} simulations to estimate the effect of censored data on the actual trip patterns~\cite{negahban2019simulation,negahban2022estimating}, these studies require setting a specific stochastic model in advance, and modeling errors and biases may be propagated to the unmet demand estimation.

In this work, we provide another element to further extend the analysis of traffic patterns: as important commercial areas and transit hubs concentrate a large number of users, stochastic fluctuations in these areas are likely to be more bursty than in other locations, with multiple users needing bikes in a very short interval.
These batch arrivals are particularly relevant in the morning and afternoon rush hours, when the demand for bikes is highest, and the availability of bikes is most critical.
We expect the same type of pattern to hold in high-footfall areas and tourist attractions, as these stations also experience a higher demand during the day. 
We then question the Poisson assumption, which is incompatible with simultaneous arrivals, and argue for the use of more complex models that can capture this batch arrival behavior. Our contributions are the following:
\begin{itemize}
    \item We perform a station-level statistical analysis over the New York City CitiBike dataset, testing the Poisson assumption against a batch arrival hypothesis and a self-similar traffic model drawn from communication network traffic models using a non-parametric approach;
    \item We examine the correlation between the closeness to transit hubs and commercial corridors, the overall demand, and the validity of the Poisson assumption for the bike sharing stations in the dataset;
    \item We examine the effect of the stochastic model choice and parameters on the inventory patterns at a station, drawing insights and considerations for system optimization;
    \item We consider two stations and simulate the effect of using different models on rebalancing targets, comparing it with trace-based simulations of real traffic.
\end{itemize}

The rest of the paper is organized as follows: first, we define the new models for station-level demand in Sec.~
\ref{sec:service_availability_prediction} and perform our statistical analysis over the CitiBike dataset in Sec.~\ref{sec:statistical_analysis}. Sec.~\ref{sec:results} then analyzes the demand patterns resulting from the upgraded models and their effects on rebalancing performance, and Sec.~\ref{sec:conclusions} concludes the paper and lists some avenues for possible future work.

\section{Queuing Models}
\label{sec:service_availability_prediction}

This section examines different stochastic models designed to predict service availability at an individual bike sharing station (or location, in the case of dockless bike sharing systems), ranging from simple Poisson modeling to considering heavy-tailed and highly correlated demand distributions.
Each model represents a different set of assumptions over the collective behavior of system users, allowing us to trade analytical simplicity for fidelity to real-world demand patterns.

The most common model in the literature, used in nearly all existing stochastic rebalancing approaches to model a station with $K$ stalls, is the $M/M/1/K$ queue. 
The model can also be extended to dockless systems with no fixed limit on the number of bikes in an area by using the $M/M/1$ model with an infinite buffer. 
In this case, bike drop-offs (i.e., users dropping off a bike, as the station is the closest one to their destination) correspond to new arrivals to the queue, and pick-ups (i.e., users picking up a bike to go from the station to another location) correspond to departures. 
The $M/M/1/K$ model corresponds to the common Poisson assumption over the demand process: pick-ups and drop-offs at a station are modeled as independent Poisson processes, whose rate may vary over time following daily activity cycles, but whose properties can be exploited to simplify the prediction of future station occupancy. 
Indeed, the Skellam approximation allows the system to compute the distribution of the future state of the system in closed form by ignoring the specific order of events. 
The approximation tends to fail when the station is close to empty or close to full~\cite{negahban2025note}, as failed trips (i.e., users reaching the station but not finding a bike or a stall to deposit their bike) have a censoring effect on the process that the Skellam approximation neglects, but it is still widely used for optimization purposes~\cite{seo2022rebalancing}.

In this work, we propose two extensions of this basic model: firstly, we consider a \emph{batch arrival} model that takes into account burstiness in the demand process. 
As we discussed above, closely spaced pick-ups or drop-offs may arise from multi-modal travel, leisure trips, commercial activities, or groups traveling together.
A Poisson process with a fixed rate cannot correctly model activity bursts, and the simplest modeling choice to is to consider demand bursts as batches of nearly simultaneous bicycle pick-ups or drop-offs. 
The batch arrival model extends the $M/M/1/K$ model by considering batches that may contain one or multiple users instead of individual pick-ups as the Poisson events; the size of the batches may be estimated from the data or drawn from a known distribution~\cite{choudhury1998batch}.

\begin{table}[t]
\centering
\caption{Summary of the features of different queuing models.}
\footnotesize{\begin{tabular}{rcccc}
\toprule
 & Skellam & Poisson & Batches & Pareto\\ \midrule
Computationally simple  & \textcolor{limegreen}{\cmark} & $\sim$ & $\sim$ & \textcolor{red}{\xmark}\\
Accurate transient & \textcolor{red}{\xmark} & \textcolor{limegreen}{\cmark} & \textcolor{limegreen}{\cmark} & \textcolor{limegreen}{\cmark}\\
Activity bursts & \textcolor{red}{\xmark} & \textcolor{red}{\xmark} & \textcolor{limegreen}{\cmark} & \textcolor{limegreen}{\cmark}\\
Long-tailed behavior & \textcolor{red}{\xmark} & \textcolor{red}{\xmark} & \textcolor{red}{\xmark} & \textcolor{limegreen}{\cmark}\\
                    \bottomrule
\end{tabular}\label{tab:models}}
\end{table}

The second model we present draws from the communication network literature: analyses of aggregate Internet traffic showed its \emph{self-similarity}~\cite{crovella2002self}, i.e., the fact that similar patterns appear when observing traffic at different timescales, as in fractal objects. 
Self-similarity is caused by burstiness at multiple timescales: in a bike sharing network, this would correspond to an intermittent demand behavior, with multiple clustered pick-ups followed by longer periods of relative inactivity, both when looking at minute-by-minute patterns and hourly or even daily traffic. 
Self-similarity has been observed in human mobility~\cite{jiang2023revealing}, and it can be used to model long-range correlations over time. Following the studies on Internet traffic~\cite{gordon1995pareto}, our model uses a Pareto distribution to model the time between pick-up events~\cite{harris1968pareto}, transforming the queuing model into an $M/\text{Par}/1/K$. 
Unfortunately, Pareto queues do not admit closed-form results~\cite{gross2002difficulties}, but their evolution can be approximated with a \gls{mcmc} approach~\cite{aminzadeh2022bayesian}.

Naturally, the demand process may be represented by more complex models, such as non-homogeneous Poisson processes~\cite{massey1996estimating}, but the complexity of estimating the model parameters and the failure probability is also a significant concern.
The common goal of our extended formulations is to better capture the demand patterns, improving the estimation of the expected failure rate over a fixed horizon and thereby guiding capacity planning and rebalancing decisions, while maintaining a relatively low computational complexity and a manageable number of parameters to estimate. 
Table~\ref{tab:models} provides a quick overview of the features of different models. 
The $M/M/1/K$ model and its approximation through the Skellam distribution are the most common models in the bike sharing literature, and are computationally manageable, but they fail to capture the bursty demand patterns that arises in high-traffic areas during rush hours, and long-tailed inter-arrival times. 
The trade-off between computational and modeling effort and model accuracy will be discussed in the following.

\subsection{The $M/M/1/K$ model}
\label{subsec:mm1k_model}
Bike sharing research frequently models the occupancy of individual stations as $M/M/1/K$ queues~\cite{Schuijbroek2017,CATA2024:Bike_sharing_systems_via,li2016queueinganalysislargescalebike,Ekwedike2021}.
This is a queuing model that describes a system with a single server, where arrivals follow a Poisson process and service times are exponentially distributed \cite{Kendall1953}.
In this context, the model is adapted to represent a bike sharing station with a maximum capacity of $K$ bikes, in which  drop-off events (bike returns) to the station are treated as Poisson arrivals at some rate $\lambda$, while pick-up events (bike rentals) are treated as exponential services with rate $\mu$.

The state $S(t)$ of the Markov chain is the number of bikes at the station at time $t$ and takes values in the state space $\mathcal{S} = \{0, 1, \ldots, K\}$, where state $0$ represents the case in which there are no bikes to rent, while state $K$ represents a case in which all stalls are occupied. 
We will refer to stations in these states as empty and full, respectively.
Dockless systems can be modeled as infinite-buffer queues, as bikes can always be parked in an area regardless of the number of extant bikes.

If a user arrives to pick up a bike when $S(t)=0$ or to return a bike when $S(t)=K$, the request cannot be served and the customer leaves.
This $M/M/1/K$ formulation thus captures the stochastic dynamics of a single station’s inventory, assuming that queuing, waiting, or redirection to other stations are not possible for unsatisfied users.

\subsubsection{Future state distribution}

Process ${S(t)}_{t\ge0}$ is a birth–death continuous-time Markov chain with birth rate $\lambda$ and death rate $\mu$ truncated at $K$.
If the station is in state $k$, each arrival causes $k\to k+1$ at rate $\lambda$ (only if $k<K$), and a departure causes $k\to k-1$ at rate $\mu$ (only if $k>0$). The infinitesimal Kolmogorov equations~\cite{kolmogorov1931analytischen} for the state probabilities $P_k(t)=\Pr\{S(t)=k\}$ are
\begin{equation}
\frac{dP_k}{dt} =\begin{cases}
    \mu\, P_1 - \lambda\, P_0,&\text{if }k=0;\\
    \lambda\, P_{k-1} + \mu\, P_{k+1} - (\lambda + \mu)\, P_k, &\text{if }0<k<K;\\
    \lambda\, P_{K-1} - \mu\, P_K, &\text{if }k=K,
\end{cases}
\end{equation}
where we omitted index $t$ for the sake of readability.
These linear differential equations can be solved to obtain the transient state distribution $P_k(t)$ for any initial condition.
In fact, the $M/M/1/K$ queue is analytically tractable: classical results give a closed-form solution for $P_k(t)$ via eigenvalue expansion.
Specifically, starting from an initial state $S(0)=s$, the transient probability can be expressed as a stationary term plus decaying exponential modes~\cite{morse1958queues}:
\begin{equation}\label{eq:mm1k_transient}
\begin{aligned}
P_k(t|s)=&\Pr\{ S(t) = k \mid S(0) = s \}\\
=& \pi_k + \sum_{{j=1}}^{K} C_j(s, k) e^{-\omega_j t},
\end{aligned}
\end{equation}
where ${\omega_j}$ are the $K$ non-zero eigenvalues of the system generator matrix and coefficients $C_j(s,k)$ depend on the initial state $s$.

\subsubsection{Future failure probability}

The $M/M/1/K$ model allows evaluation of future failure probabilities over a given time interval.
Given an initial inventory $S(0)=s$, one can obtain $P_0(t)$ and $P_K(t)$ from the transient solution in~\eqref{eq:mm1k_transient}, which describes the time-dependent probabilities of station outage (empty or full) at time $t$.
From these, the instantaneous failure rate at time $t$ can be defined as
\begin{equation}
\varphi(t|s) = \lambda P_K(t|s) + \mu P_0(t|s),
\end{equation}
representing the total rate at which users are failing to rent or dock at that moment.
This quantity starts from an initial value determined by $s$ and evolves as the station occupancy distribution relaxes toward equilibrium. In order to compute the expected failure rate over time, $\varphi(t|s)$ can be integrated numerically using several efficient methods:
\begin{equation}
    \Phi(T|s)=\int_{0}^T \varphi(t|s) dt.
\end{equation}

\subsubsection{The Skellam approximation}
\label{subsec:skellam_approximation}
The Skellam distribution, defined by \cite{Skellam1946}, is a discrete probability distribution that describes the difference between two independent Poisson-distributed random variables.
In this application, the distribution is used over a period $T$ with the same average arrival and departure rates as the original model, thereby approximating the \gls{pdf} as:
\begin{equation}
  p_{Sk}(k;\lambda,\mu,T) = e^{-T(\lambda+\mu)} \left(\lambda\mu T^2\right)^{\frac{k}{2}} I_{|k|}\left(2T\sqrt{\lambda\mu} \, \right),
\end{equation}
where $\lambda$ and $\mu$ are the arrival and departure rates in the considered period, respectively, $k$ is the net change in the period, and $I_{|k|}(\cdot)$ denotes the modified Bessel function of the first kind, as given by \cite{abramowitz+stegun}.
However, the Skellam distribution only models the station occupancy at the end of the period, without modeling the dynamics during the period~\cite{negahban2025note}. This leads to two errors in the failure estimation: firstly, the system may enter states $0$ or $K$, then leave them before the end of the period, causing failures that are not captured by the Skellam distribution. Secondly, the Poisson counts are censored, as failed requests in states $0$ and $K$ do not actually change the state, and the final distribution thus suffers from an approximation error.

The expected number of failures is determined by first evaluating the net change in the number of bikes $n$.
For an initial state (i.e., initial number of bikes) $n_0$, the expected failure rate $\Phi(T|s)$ is
\begin{equation}
\begin{aligned}
  \Phi(T|S(0)=s) = \sum_{\mathclap{k=-N}}^{N}\frac{p_{Sk}(k;\lambda,\mu,T)}{T}\\
  \times\big[(s+k-K) \cdot \mathbf{1}_{\{s+k > K\}}-(s+k) \cdot \mathbf{1}_{\{s+k < 0\}}\big],
  \end{aligned}
\end{equation}
where $k$ is truncated to the interval $[-N, N]$ such that $P(|k| \geq N) < \varepsilon$, and $K$ represents the station capacity.
Specifically, if $s+k < 0$, the failure is quantified as $-(s+k)$, while if $s+k > K$, the failure is $(s+k-K)$.

\subsection{Batch arrivals}
\label{subsec:batch_arrivals}

We then present the batch arrival model, which extends the definition of the $M/M/1/K$ queue to a more general \gls{ctmc}. We consider two types of events:
\begin{enumerate}
  \item \textbf{Batch drop-off events} follow a Poisson process with rate $\lambda$. The number of simultaneous returns $b_{\mathrm{DO}}$ has distribution $\sigma_b=\Pr\{b_{\mathrm{DO}}=b\}$, with maximum batch size $B_{\mathrm{DO}}$. In state $s$, a batch of size $b$ changes the state to $\min(s+b,K)$, with $\max(0,b-(K-s))$ rejected customers.
  \item \textbf{Batch pick-up events} follow an independent Poisson process with rate $\mu$. The number of simultaneous requests $b_{\mathrm{PU}}$ has distribution $\theta_b=\Pr\{b_{\mathrm{PU}}=b\}$, with maximum batch size $B_{\mathrm{PU}}$. In state $s$, a batch of size $b$ changes the state to $\max(s-b,0)$, with $\max(0,b-s)$ rejected customers.
\end{enumerate}
Batch sizes are positive integers, drawn independently at each event, and all parameters are constant within the considered time interval.  Size-one batches include individual requests: setting $\sigma_1=1$ and $\theta_1=1$ recovers the $M/M/1/K$ model.

\begin{figure}[t]
    \centering
    \resizebox{\fwidth}{!}{%
\begin{tikzpicture}[->, >=Stealth, semithick,
    state/.style={circle, draw, minimum size=0.65cm},
    every node/.style={font=\footnotesize}]
  \foreach \i in {0,...,4}
    \node[state] (\i) at (1.65*\i,0) {$\i$};
  \path
    (0) edge[bend left=22] node[above] {$\lambda\sigma_1$} (1)
    (1) edge[bend left=22] node[above] {$\lambda\sigma_1$} (2)
    (2) edge[bend left=22] node[above] {$\lambda\sigma_1$} (3)
    (3) edge[bend left=22] node[above] {$\lambda$} (4)
    (1) edge[bend left=22] node[below] {$\mu$} (0)
    (2) edge[bend left=22] node[below] {$\mu\theta_1$} (1)
    (3) edge[bend left=22] node[below] {$\mu\theta_1$} (2)
    (4) edge[bend left=22] node[below] {$\mu\theta_1$} (3);
  \path[color1]
    (0) edge[out=65,in=115] node[above] {$\lambda\sigma_2$} (2)
    (1) edge[out=65,in=115] node[above] {$\lambda\sigma_2$} (3)
    (2) edge[out=65,in=115] node[above] {$\lambda\sigma_2$} (4)
    (2) edge[out=245,in=295] node[below] {$\mu\theta_2$} (0)
    (3) edge[out=245,in=295] node[below] {$\mu\theta_2$} (1)
    (4) edge[out=245,in=295] node[below] {$\mu\theta_2$} (2);
\end{tikzpicture}}
    \caption{Flow diagram for a station with capacity $K=4$ and $b_{\mathrm{PU}},b_{\mathrm{DO}}\in\{1,2\}$.}
    \label{fig:flow diagram}
\end{figure}
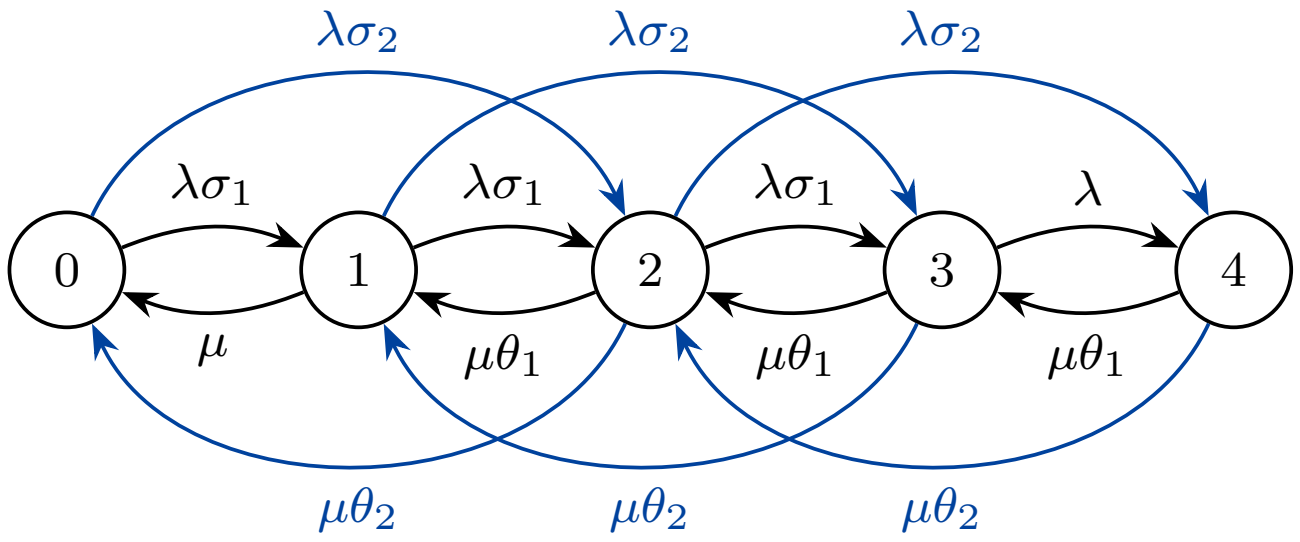

While $\lambda$ and $\mu$ are the rates of return and pick-up batches, the total demand is given by $\lambda\mathbb{E}[b_{\mathrm{DO}}]$ and $\mu\mathbb{E}[b_{\mathrm{PU}}]$. The overall event rate in state $s$ is
\begin{equation}
    r_s = \begin{cases}
    \lambda, & s=0,\\
    \lambda+\mu, & 0<s<K,\\
    \mu, & s=K.
    \end{cases}
\end{equation}
The \gls{ctmc} is characterized by its infinitesimal generator matrix $\mathbf{Q}$, whose elements, for $i,j\in\mathcal{S}$, are
\begin{equation}
    q_{i,j}=\begin{cases}
    -r_i, & j=i,\\[1mm]
    \lambda\sigma_{j-i}, & i<j<K,\\[1mm]
    \displaystyle\lambda\sum_{b=K-i}^{B_{\mathrm{DO}}}\sigma_b, & i<K,\ j=K,\\[2mm]
    \mu\theta_{i-j}, & 0<j<i,\\[1mm]
    \displaystyle\mu\sum_{b=i}^{B_{\mathrm{PU}}}\theta_b, & i>0,\ j=0,\\[2mm]
    0, & \text{otherwise}.
    \end{cases}
\end{equation}
For a station with capacity $K=4$ and $B_{\mathrm{PU}}=B_{\mathrm{DO}}=2$, the matrix is
\begin{equation}
    \mathbf{Q} =
    \begin{pmatrix}
    -\lambda & \lambda\sigma_1 & \lambda\sigma_2 & 0 & 0 \\[1mm]
    \mu & -(\lambda+\mu) & \lambda\sigma_1 & \lambda\sigma_2 & 0 \\[1mm]
    \mu\theta_2 & \mu\theta_1 & -(\lambda+\mu) & \lambda\sigma_1 & \lambda\sigma_2 \\[1mm]
    0 & \mu\theta_2 & \mu\theta_1 & -(\lambda+\mu) & \lambda \\[1mm]
    0 & 0 & \mu\theta_2 & \mu\theta_1 & -\mu
    \end{pmatrix},
\end{equation}

and the corresponding flow diagram is shown in Fig.~\ref{fig:flow diagram}. Each node represents a state $i\in\mathcal{S}$, and each arc $(i,j)$, with $i\ne j$, has weight $q_{i,j}>0$. Self-transitions are not considered, since $q_{i,i}>0$ for any $i\in\mathcal{S}$.

To simplify the calculations and analysis of the \gls{ctmc}, we consider its embedded Markov chain.
The embedded Markov chain is a \gls{dtmc} created by sampling the original \gls{ctmc} at the occurrence of any event.
This approach transforms the continuous-time process into a discrete sequence of states, reducing the complexity and the computational effort required. The transition probabilities for the embedded \gls{dtmc} are defined as $
    p_{i,j} = q_{i,j}r_i^{-1}$.
For each row of the transition matrix $\mathbf{P}$, the probabilities are 
\begin{equation}
    p_{i,j}=\begin{cases}
    \mu(\lambda+\mu)^{-1}, & i=j=0,\\[1mm]
    \lambda(\lambda+\mu)^{-1}, & i=j=K,\\[1mm]
    \lambda\sigma_{j-i}(\lambda+\mu)^{-1}, & i<j<K,\\[1mm]
    \displaystyle\frac{\lambda}{\lambda+\mu}\sum_{b=K-i}^{B_{\mathrm{DO}}}\sigma_b, & i<K,\ j=K,\\[2mm]
    \mu\theta_{i-j}(\lambda+\mu)^{-1}, & 0<j<i,\\[1mm]
    \displaystyle\frac{\mu}{\lambda+\mu}\sum_{b=i}^{B_{\mathrm{PU}}}\theta_b, & i>0,\ j=0,\\[2mm]
    0, & \text{otherwise}.
    \end{cases}
\end{equation}

The transient failure rate considers the time-dependent failure rate of the system and can be obtained by the transition matrix of the embedded \gls{dtmc} in the time interval \(t\), $\mathbf{P}(t)$.
This matrix can be calculated exploiting the Kolmogorov forward equations, starting with the initial distribution $\mathbf{p}(0)$:
\begin{equation}
    \mathbf{p}(t) = \mathbf{p}(0) \, e^{\mathbf{Q}t}.
\end{equation}
Here, $e^{\mathbf{Q}t}$ gives transition probabilities after time $t$ has elapsed, whereas $\mathbf{P}$ gives transition probabilities after the next event. 
In addition to failures at empty and full stations, batches can be partially rejected when their size exceeds the available bikes or stalls. The overall transient failure rate is therefore
\begin{equation}
\begin{aligned}
\varphi(t|s)=\sum_{k=0}^{K}p_k(t|s)\Bigg[&
    \mu\sum_{b=k+1}^{B_{\mathrm{PU}}}(b-k)\theta_b\\
    &+\lambda\sum_{b=K-k+1}^{B_{\mathrm{DO}}}(b-K+k)\sigma_b\Bigg].
\end{aligned}
\end{equation} 
The expected number of failures is obtained by integrating the failure rate over the period.

\subsection{The $M/\text{Par}/1/K$ model}
\label{subsec:pareto_distribution}

The Pareto distribution is a heavy-tailed probability distribution defined by its \gls{cdf}:
\begin{equation}
F_X(x) \;=\; 1 - \left(\frac{x_m}{x}\right)^{\alpha}, \qquad x \ge x_m \;,
\end{equation}
where $\alpha>0$ is the shape parameter and $x_m>0$ is a minimum scale parameter. The corresponding \gls{pdf} is:
\begin{equation}
f_X(x) = \frac{\alpha\, x_m^{\alpha}}{x^{\alpha+1}}, \qquad x \ge x_m \;.
\end{equation}
This power-law form implies that the distribution has a heavy tail: as $x\to\infty$, the Pareto \gls{pdf} decays only polynomially ($\propto x^{-(\alpha+1)}$), in contrast to light-tailed distributions such as the exponential distribution, which decays exponentially. In practical terms, extremely large values with respect to the mean are far more likely under a Pareto distribution than under an exponential distribution.
For example, a very long inter-arrival time between two bike pick-ups has a non-negligible probability in a Pareto model, whereas an exponential model would underestimate the frequency of such long gaps, or, conversely, estimate a larger mean to accommodate these outliers. 
Additionally, the Pareto distribution has a decreasing hazard function $h(x) = \alpha/x$. This means that Pareto inter-arrivals exhibit a self-similarity effect:the longer the waiting time already experienced, the lower the instantaneous rate of the next event. 
In other words, short inter-arrival intervals are more common, but the longer a wait has already lasted, the more likely it is to last even longer~\cite{Nair2022}.

We assume that bike drop-offs follow a Poisson process with rate $\lambda$ as in the previous models, but bike pick-ups follow a renewal process with Pareto-distributed inter-arrival times with parameter $\alpha$.
This choice captures bursts of rental activity, interspersed between longer periods without any activity.
We note that such heavy-tail modeling approach is coherent with other human-driven demand systems, since human activity often exhibits bursty, fat-tailed inter-event times \cite{Barabsi2005}. 
Replacing exponential pick-up times with Pareto-distributed times fundamentally changes the station model.
The process ${S(t)}$ no longer respects the Markov property, since the future evolution depends on how long it has been since the last pick-up event, and the system can be described as a semi-Markov process or a renewal process modulating the departures. 
While it is possible to formulate an embedded Markov chain by augmenting the state with the residual time until the next pick-up, the resulting model is significantly more complex to analyze analytically.
In particular, the transition probabilities for the embedded chain involve convolution integrals of the exponential and Pareto distributions (to decide whether a drop-off or a pick-up occurs next), which do not yield simple closed-form expressions.
For instance, if the station currently has $s$ bikes ($0<s<K$), the probability that the next event is a pick-up (rather than a drop-off) would be
\begin{equation}
\begin{aligned}
P(\text{pick-up next} \mid X = s) = \int_{0}^{\infty}\Pr\{\text{pick-up at time } t\}\\
\times\Pr\{\text{no drop-off by time } t\} \; dt,
\end{aligned}
\end{equation}
which leads to an expression involving the exponential survival function and the Pareto inter-arrival density.
Such integrals can be expressed in terms of incomplete gamma functions, but the result is cumbersome and lacks the elegant simplicity of the exponential case.
This is a well-known situation in queuing systems with heavy-tailed service or inter-arrival distributions, and analytical results often require either simplifying assumptions or asymptotic approximations \cite{Borst2023, Asmussen2000}.

Given the analytical intractability of the Pareto model, we resort to a \gls{mcmc} simulation method to estimate the failure metrics of the station.
The simulation generates two independent event streams, with exponential inter-arrival times of rate $\lambda$ for drop-offs and Pareto inter-arrival times with parameters $x_m$ and $\alpha$ for pick-ups.
Each run starts with $S(0)=s$ bikes and processes requests in chronological order. At each event, we update the inventory and record any rejected requests. This yields one sample path of the inventory process $S(t)$ and its associated failure counts.
We average the failure metrics across $N$ independent runs.

\section{Statistical Analysis}
\label{sec:statistical_analysis}

In this section, we present an accuracy analysis of the models we presented above over real-world data from the New York City CitiBike system.
The analysis resulted in the categorization of bike sharing stations according to their event patterns, discussing the features that allow the use of simpler models and the types of stations that have more complex demand patterns. 
Furthermore, we provide insights into spatial and temporal patterns of bike sharing demand, which can be used to guide the design of more efficient and reliable systems.

\subsection{Dataset (NYC CitiBike)}
\label{subsec:dataset}

As of September 2026, CitiBike operates a fleet of nearly $39\,000$ bikes distributed across over $2\,500$ stations covering wide swaths of New York City and Jersey City\footnote{`Citi bike monthly reports, 2025', \url{https://citibikenyc.com/system-data/operating-reports}}, serving more than $100\,000$ users per day.
The company provides monthly datasets that include detailed information about all trips made, such as the starting and ending stations, start and end times, bike ID, and user type.\footnote{CitiBike System Data, \url{https://citibikenyc.com/system-data}}

In the following, we also consider the distance between CitiBike stations and the closest subway stations. Subway data is provided by the Metropolitan Transportation Authority (MTA) of New York City through NYC Planning Labs' Carto database.\footnote{NYC Planning Labs, \url{https://planninglabs.carto.com/api/v2/sql?q=SELECT+*+FROM+mta_subway_stops&format=GeoJSON}} This dataset contains geographical information about New York City subway stations.
To analyze possible correlations between station characteristics and highly frequented areas, we also consider high-footfall locations on Manhattan Island south of 59th Street and Central Park South, as identified by the NYC Department of Transportation (DOT) Bi-Annual Pedestrian Counts.\footnote{DOT Bi-Annual Pedestrian Counts, \url{https://data.cityofnewyork.us/Transportation/Bi-Annual-Pedestrian-Counts/cqsj-cfgu/about_data}}
The selected locations are the busiest within the eligible monitoring sample, rather than a citywide ranking of the city's most-visited places. The complete set of monitored locations are available in the NYC Open Data map\footnote{Monitored Locations, \url{https://data.cityofnewyork.us/Transportation/Bi-Annual-Pedestrian-Counts-Map-/2de2-6x2h}}, but we restrict the analysis to Manhattan Island south of 59th Street and Central Park South. This area contains 31 footfall points and 90 subway reference points.

For this analysis, only the months of May 2022, May 2023, and May 2024 were considered. The month of May was chosen because it avoids the system's minimum usage in January and February, as users are typically less active due to weather conditions, and maximum usage in July and August, during which users are more active due to the summer season.
Moreover, the choice of 2022 as a starting date was motivated by the need to avoid any residual effects from the acute phase of the COVID-19 pandemic and related prevention measures, which significantly affected the system in 2020 and 2021.

We also tried to consider homogeneous conditions by only considering weekdays, specifically from Monday to Friday, and focusing on three one-hour slots. The first slot is between $8$ and $9$~AM, corresponding to the morning rush hour, while the second is between $5$ and $6$~PM, corresponding to the evening traffic peak. We also considered a third slot between $12$ and $1$~PM, which is indicative of weekday traffic without being primarily driven by commuters.
However, Sec.~\ref{subsec:ks_results} provides a comparison between the patterns we observed and those present on weekends and in November of the same years, to assess how the classification changes outside the main observation period.
In all these periods, we excluded stations with no trips or a single trip within each period from the analysis, as we have no inter-arrival times to analyze.

Weather data collected in Central Park, Manhattan, provided by Iowa State University,\footnote{Iowa Environmental Mesonet (IEM), \url{https://mesonet.agron.iastate.edu/request/download.phtml?network=NY_ASOS}} was used to exclude rainy intervals from the dataset on an hourly basis, as rain is known to greatly reduce bike sharing demand~\cite{kim2018investigation}: the number of rides during rainy spells is about 20 times lower than under dry conditions.

Finally, we observe that the listed trips are a lower bound to the real demand at each station, as failed trips are never registered: if a user walks to another station, or even changes their mode of transportation entirely because of the lack of available bikes, this information is never recorded in the system usage data. As we discussed above,  this \emph{censoring} issue is present in all similar analyses in the literature, and is extremely hard to solve: existing approaches use models~\cite{negahban2019simulation}
or machine learning approaches~\cite{huttel2022modeling}, but the ground truth is extremely hard to obtain. While we recognize the importance of this issue to draw actual policy conclusions~\cite{li2026when}, in the following, we will consider system usage data as an acceptable proxy for the actual demand.

\begin{table*}[t]
\centering
\caption{Joint KS categories for \gls{pu} (rows) and \gls{do} (columns) events, restricted to stations classified in both directions. The upper entry gives the station count and its share of these stations. The lower entry gives the share of all observed events in the slot occurring at those stations, including events at unclassified stations outside in the denominator.}
\label{tab:ks_categories_detailed}\label{tab:ks_categories}
\scriptsize
\setlength{\tabcolsep}{2pt}
\begin{tabular*}{\textwidth}{@{\extracolsep{\fill}}l*{12}{c}@{}}
\toprule
 & \multicolumn{4}{c}{8--9 AM ($n=1\,548$)} & \multicolumn{4}{c}{12--1 PM ($n=1\,549$)} & \multicolumn{4}{c}{5--6 PM ($n=1\,878$)} \\
\cmidrule(lr){2-5}\cmidrule(lr){6-9}\cmidrule(lr){10-13}
 & \gls{do} 1 & \gls{do} 2 & \gls{do} 3 & \gls{do} 4 & \gls{do} 1 & \gls{do} 2 & \gls{do} 3 & \gls{do} 4 & \gls{do} 1 & \gls{do} 2 & \gls{do} 3 & \gls{do} 4 \\
\midrule
\multirow{2}{*}{\gls{pu} 1} & 1\,419 (91.67\%) & 43 (2.78\%) & 15 (0.97\%) & 8 (0.52\%) & 1\,389 (89.67\%) & 41 (2.65\%) & 19 (1.23\%) & 2 (0.13\%) & 1\,641 (87.38\%) & 77 (4.10\%) & 10 (0.53\%) & 1 (0.05\%) \\
 & 81.30\% & 5.47\% & 0.95\% & 1.63\% & 81.21\% & 4.67\% & 0.78\% & 0.26\% & 74.65\% & 7.69\% & 0.56\% & 0.22\% \\
\addlinespace[2pt]
\multirow{2}{*}{\gls{pu} 2} & 31 (2.00\%) & 4 (0.26\%) & 0 (0.00\%) & 2 (0.13\%) & 36 (2.32\%) & 31 (2.00\%) & 1 (0.06\%) & 0 (0.00\%) & 71 (3.78\%) & 39 (2.08\%) & 0 (0.00\%) & 1 (0.05\%) \\
 & 4.10\% & 0.65\% & 0.00\% & 0.51\% & 3.02\% & 5.31\% & 0.01\% & 0.00\% & 5.79\% & 6.31\% & 0.00\% & 0.24\% \\
\addlinespace[2pt]
\multirow{2}{*}{\gls{pu} 3} & 18 (1.16\%) & 2 (0.13\%) & 0 (0.00\%) & 1 (0.06\%) & 18 (1.16\%) & 2 (0.13\%) & 0 (0.00\%) & 1 (0.06\%) & 20 (1.06\%) & 4 (0.21\%) & 0 (0.00\%) & 0 (0.00\%) \\
 & 1.44\% & 0.44\% & 0.00\% & 0.25\% & 0.49\% & 0.10\% & 0.00\% & 0.01\% & 1.16\% & 0.37\% & 0.00\% & 0.00\% \\
\addlinespace[2pt]
\multirow{2}{*}{\gls{pu} 4} & 1 (0.06\%) & 4 (0.26\%) & 0 (0.00\%) & 0 (0.00\%) & 4 (0.26\%) & 5 (0.32\%) & 0 (0.00\%) & 0 (0.00\%) & 10 (0.53\%) & 4 (0.21\%) & 0 (0.00\%) & 0 (0.00\%) \\
 & 0.10\% & 0.74\% & 0.00\% & 0.00\% & 0.35\% & 1.37\% & 0.00\% & 0.00\% & 1.48\% & 0.82\% & 0.00\% & 0.00\% \\
\bottomrule
\end{tabular*}
\end{table*}

\subsection{The Kolmogorov-Smirnov test}
\label{subsec:ks_test}

The \gls{ks} test is a nonparametric goodness-of-fit test used to determine whether an empirical sample comes from a specified distribution \cite{Chakravarti1967}.
It is based on the empirical \gls{cdf} $F_n(x)$ of the sample and the  \gls{cdf} $F(x)$ of the hypothesized distribution. The test statistic is defined as the maximum absolute difference between these two:
\begin{equation}
    D_n \;=\; \sup_{x \in \mathbb{R}} \;\big| F_n(x) - F(x) \big|\,,
\end{equation}
which measures the largest deviation of the empirical data from the theoretical model.
Under the null hypothesis $H_0$ that the data follow the specified distribution, $D_n$ has a known limiting distribution (the Kolmogorov distribution) that allows computation of a p-value for the goodness-of-fit.
If the p-value is below a chosen significance level (set to $\alpha = 0.05$ in this study, following the convention documented by \cite{Cowles1982}), one rejects $H_0$ and concludes that the data do not follow the hypothesized law; conversely, a high p-value indicates no significant evidence against the assumed distribution.

Our goal is to assess whether the sequence of inter-arrival times of bike pick-ups and drop-offs at each station follow an exponential distribution, which would be consistent with the $M/M/1/K$ model. We perform a separate \gls{ks} test for each station in each hour-long period and direction of event, to identify stations whose inter-arrival times deviate significantly from the exponential distribution.
The null hypothesis in each case is that the station's inter-arrival times in that timeslot are sampled from an exponential distribution $\text{Exp}(\lambda)$ with some rate $\lambda$. This parameter is
estimated from the data as the inverse of the sample mean inter-arrival time.
However, the \gls{ks} test assumes the distribution is fully specified \emph{a priori}, and estimating parameters from the same data invalidates the test~\cite{Lilliefors1967}. We thus employed a \textit{k}-fold cross-validation strategy, splitting the data into $k=3$ subsets.
Two folds (roughly $2/3$ of the data for each pair station-timeslot) are used for training the model (i.e. to estimate the exponential rate $\hat{\lambda}$), while the remaining fold (roughly $1/3$ of the data) is used as a validation set on which the \gls{ks} test statistic and p-value are computed against the $Exp(\hat{\lambda})$ distribution.
We repeat this procedure for all three folds, rotating the validation fold each time, and then average the \gls{ks} statistics and p-values across the three iterations.

\subsection{Station characterization}
\label{subsec:ks_results}

In the batch model provided in Sec.~\ref{subsec:batch_arrivals}, batches are instantaneous, i.e., the system experiences multiple simultaneous pick-ups or drop-offs. As users arriving together may have short time offsets, we consider a threshold of $60$~s to consider events as simultaneous. We therefore examine whether the gaps of at least $60$~s, after subtracting this threshold, are consistent with an exponential distribution.

We then apply the \gls{ks} to two versions of the inter-arrival time data for each station:
\begin{enumerate}
    \item \textbf{Original dataset} (\emph{orig.}): the complete set of recorded inter-arrival times, as described in Section~\ref{subsec:dataset}.
    \item \textbf{Modified dataset} (\emph{mod.}): the inter-arrival times of at least $60$~s, with $60$~s subtracted from each retained gap.
\end{enumerate}
We then obtain two cross-validated p-values: $p_{\text{orig}}$ (for the original data test) and $p_{\text{mod}}$ (for the modified data test).
Depending on the two values obtained, we categorize each station separately for \gls{pu} and  \gls{do} events in each time slot. The categories we consider are the following:
\begin{enumerate}
    \item Category 1 has $p_{\text{orig}}>0.05$ and $p_{\text{mod}}>0.05$, consistent with exponential inter-arrival times and their memoryless property;
    \item Category 2 has $p_{\text{orig}}\leq0.05$ and $p_{\text{mod}}>0.05$, which supports accounting for short-gap clustering through a batch arrival model;
    \item Category 3 has $p_{\text{orig}}>0.05$ and $p_{\text{mod}}\leq0.05$, i.e., only the original data are consistent with the exponential model. In this case, none of the models we have considered is applicable, but as we will discuss later, this case only occurs in low-traffic stations at the edges of the coverage area, which may explain the lack of statistical significance;
    \item Category 4 has $p_{\text{orig}}\leq0.05$ and $p_{\text{mod}}\leq0.05$: neither dataset is consistent with an exponential model, showing self-similarity consistent with the Pareto model.
\end{enumerate}

Table~\ref{tab:ks_categories} shows that Category 1 dominates in both directions, with $87$--$92\%$ of jointly classified stations belonging to Category 1 for both pick-ups and drop-offs. Among stations whose original exponential fit is rejected (categories 2 and 4), Category 2 accounts for about $88$--$89\%$ of pick-up processes and $83$--$98\%$ of drop-off processes. Thus, short-gap clustering is relevant to both directions, although these proportions alone do not establish its cause.

Demand burstiness in the two directions is correlated.
At midday, $31$ of the $68$ \gls{pu} Category 2 stations are in \gls{do} Category 2, while in the evening they are $39$ out of $111$. By comparison, only about $3\%$ and $5\%$ of stations outside \gls{pu} Category 2 belong to \gls{do} Category 2 in these slots. Stations in \gls{pu} Category 4 mostly belong to \gls{do} categories 1 or 2.

\begin{table}[t]
\centering
\caption{Pick-up activity and Category 2 prevalence by observation period. Upper entries give mean observed pick-ups per station and eligible day at the $955$ stations common to all datasets and slots. Lower entries give the percentage of Category 2 stations among all stations classified in that dataset and slot.}\label{tab:november_weekend_pickup_events}
\footnotesize{\begin{tabular}{rccc}
\toprule
 & 8-9 AM & 12-1 PM & 5-6 PM\\ \midrule
\multirow{2}{*}{May weekdays} & $7.65$ & $5.13$ & $11.21$\\
 & $2.6\%$ & $4.6\%$ & $6.0\%$\\[1ex]
\multirow{2}{*}{November weekdays} & $7.42$ & $4.62$ & $8.51$\\
 & $2.1\%$ & $3.4\%$ & $3.2\%$\\[1ex]
\multirow{2}{*}{May weekends} & $2.41$ & $7.69$ & $6.80$\\
 & $1.6\%$ & $7.3\%$ & $8.9\%$\\[1ex]
\multirow{2}{*}{November weekends} & $2.43$ & $6.98$ & $5.73$\\
 & $1.9\%$ & $5.9\%$ & $4.3\%$\\[1ex]
\bottomrule
\end{tabular}}
\end{table}

It is interesting to note that Category 2 stations account for a disproportionate share of traffic. \gls{pu} Category 2 comprises $2.39\%$, $4.39\%$, and $5.91\%$ of jointly classified stations, but these stations handle $5.26\%$, $8.33\%$, and $12.34\%$ of all observed events in the corresponding periods, respectively. For \gls{do} Category 2, the corresponding shares are $3.42\%$, $5.10\%$, and $6.60\%$ of stations and $7.31\%$, $11.44\%$, and $15.19\%$ of events. In particular, stations in Category 2 for both directions make up only about $2\%$ of the joint sample at midday and in the evening, yet handle $5.31\%$ and $6.31\%$ of traffic. Category 3 is uncommon in both directions; its traffic share is especially small at midday, and thus not of particular relevance.

In other words, while most stations have independent, memoryless arrival patterns, a small but significant minority would be better represented by accounting for batched pick-ups, suggesting that at those stations riders often arrive in rapid succession, particularly during the afternoon rush hour.

To examine seasonal and weekend differences, we repeated the pick-up analysis for November 2022--2024 and for weekends in both May and November. We selected November as a contrasting month with lower temperatures and shorter daylight than May. 
Table~\ref{tab:november_weekend_pickup_events} shows the mean pick-up activity in the upper entries and the prevalence of Category 2 stations in the lower entries. The results shows that May weekday activity exceeds November weekday activity in all three slots, particularly in the evening, as could be expected from seasonal weather.
Weekday activity is higher in the morning and evening than at midday, whereas weekend activity is highest at midday, which could indicate a shift from weekday commuting to recreational travel. 
These differences support the choice of May weekdays as a relatively homogeneous setting with substantial rush-hour demand. 

\begin{figure}[tp]
  \centering
  \begin{tikzpicture}
    \begin{axis}[
      hide axis,
      xmin=0, xmax=1,
      ymin=0, ymax=1,
      scale only axis,
      height=0pt,
      width=0pt,
      legend style={
        at={(0.5,0.5)},
        anchor=north,
        legend columns=3,
        column sep=0.3cm,
        font=\footnotesize,
        legend cell align=left,
        /tikz/every odd column/.append style={column sep=0.2cm},
        /tikz/every even column/.append style={column sep=0.3cm}
      },
      legend entries={Category 2, Category 3, Category 4}
    ]
    \addlegendimage{only marks, mark=*, fill=color1, draw=color1, opacity=1}
    \addlegendimage{only marks, mark=*, fill=color3, draw=color3, opacity=1}
    \addlegendimage{only marks, mark=*, fill=color2, draw=color2, opacity=1}
    \addplot [draw=none] coordinates {(0,0)};
    \end{axis}
  \end{tikzpicture}\\
  \vspace{-0.2cm}
  \subfloat[Pick-ups, 8-9 AM.]{\includegraphics[width=0.2\textwidth]{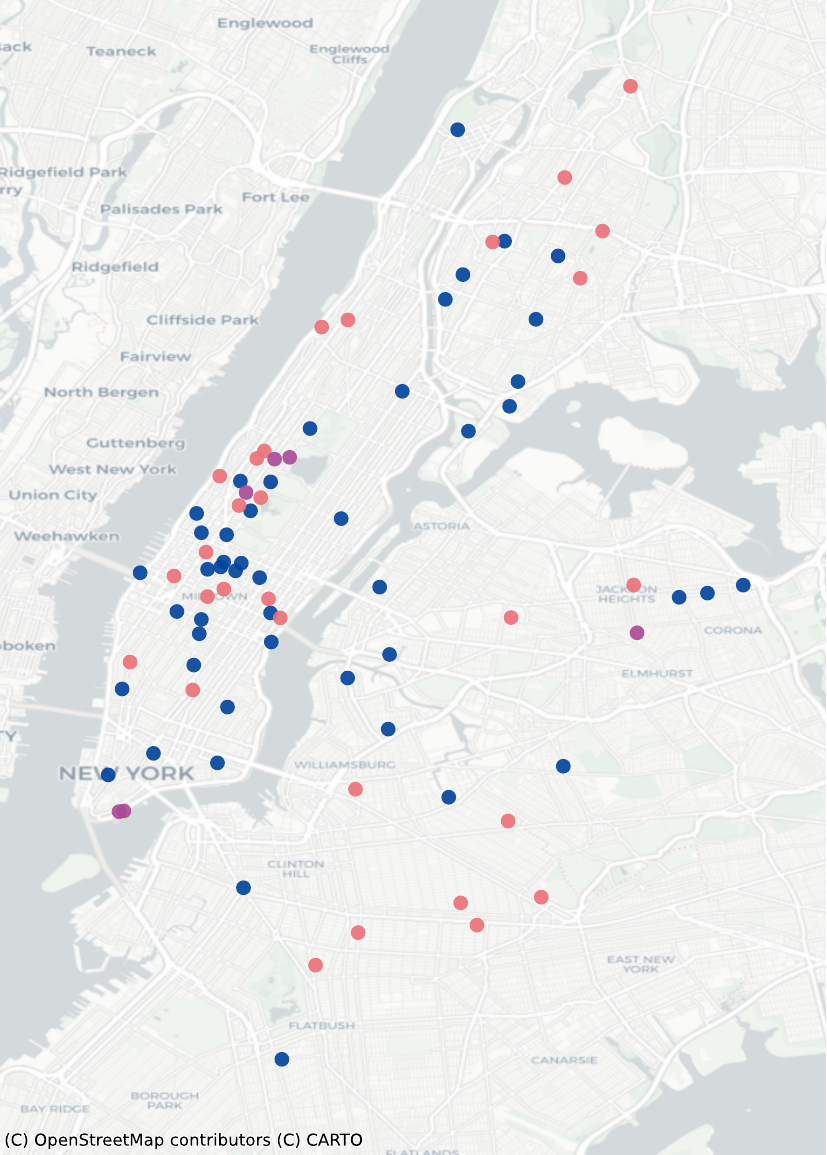}}\quad
  \subfloat[Drop-offs, 8-9 AM.]{\includegraphics[width=0.2\textwidth]{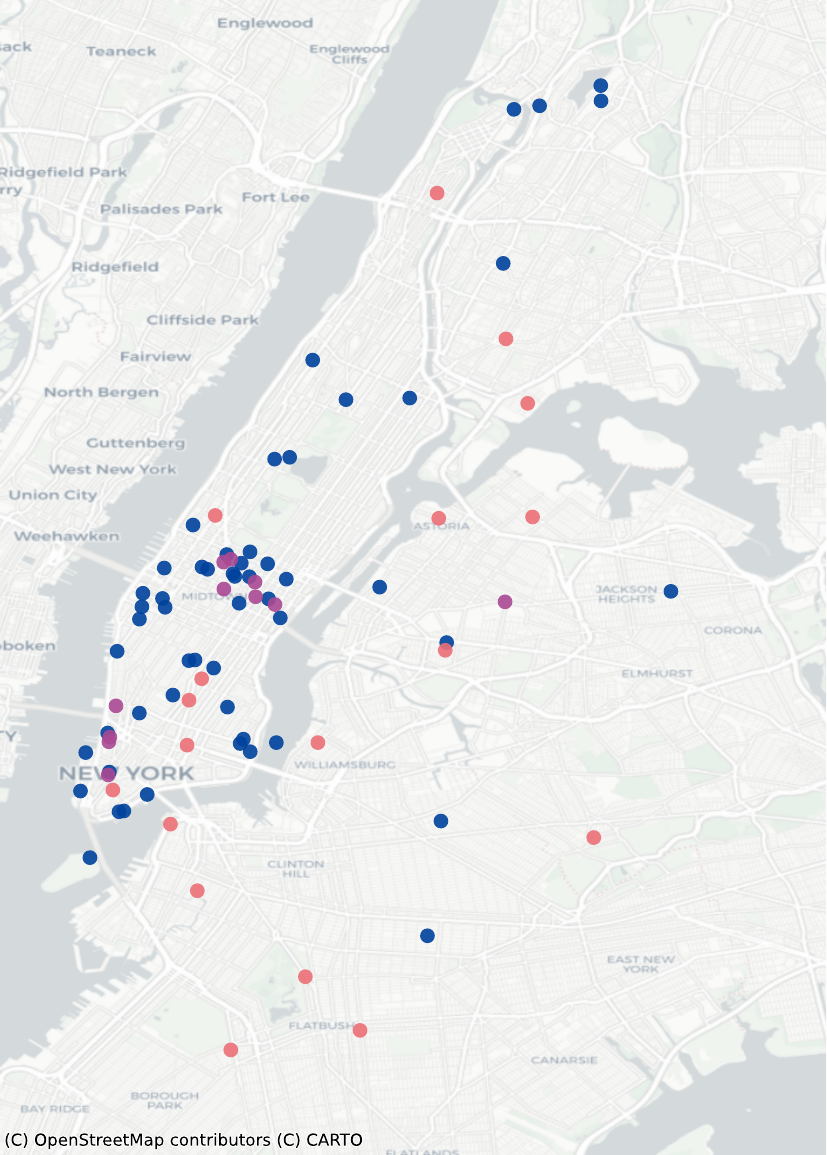}}\par
  \subfloat[Pick-ups, 12-1 PM.]{\includegraphics[width=0.2\textwidth]{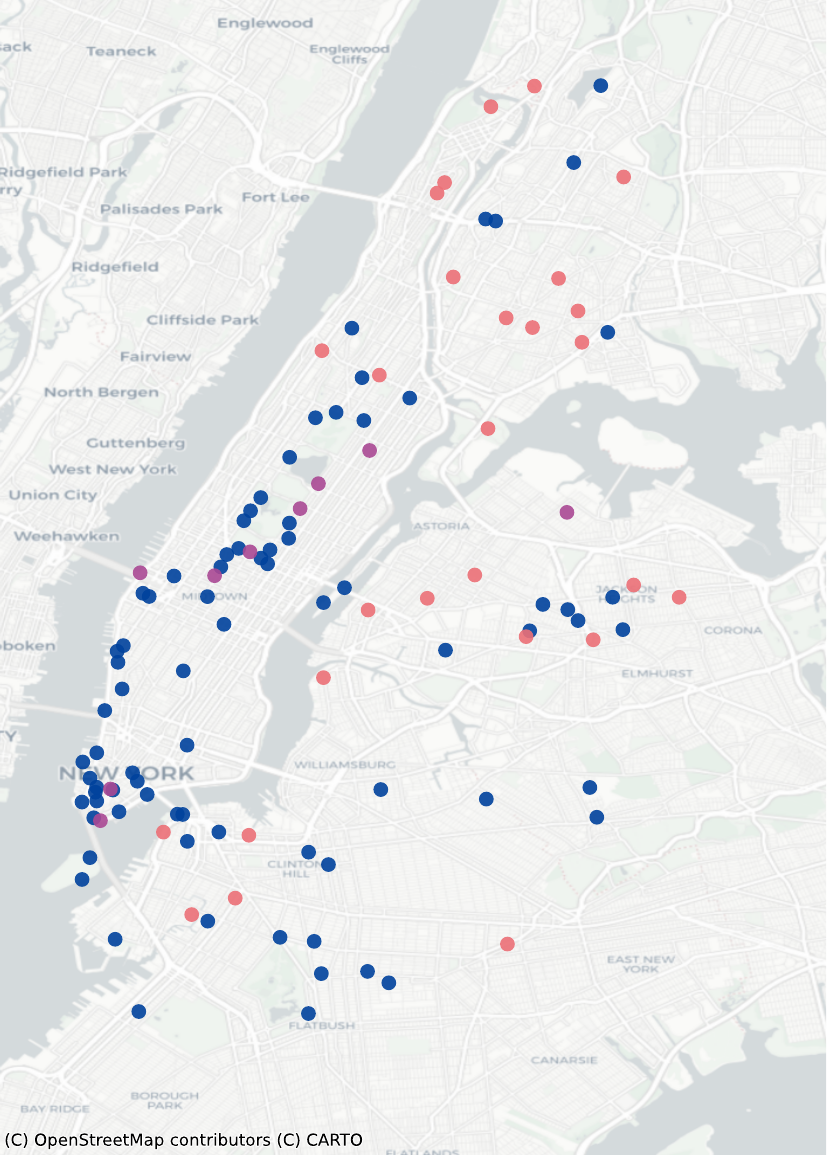}}\quad
  \subfloat[Drop-offs, 12-1 PM.]{\includegraphics[width=0.2\textwidth]{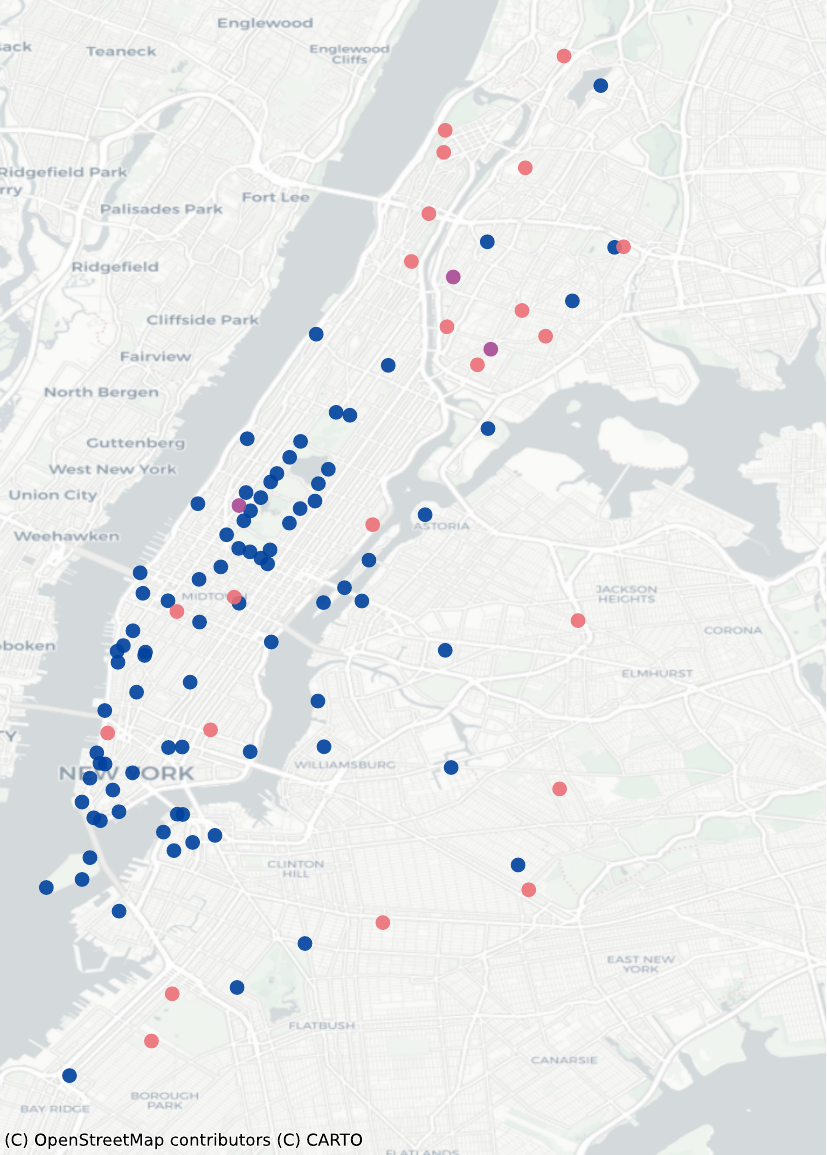}}\par
  \subfloat[Pick-ups, 5-6 PM.]{\includegraphics[width=0.2\textwidth]{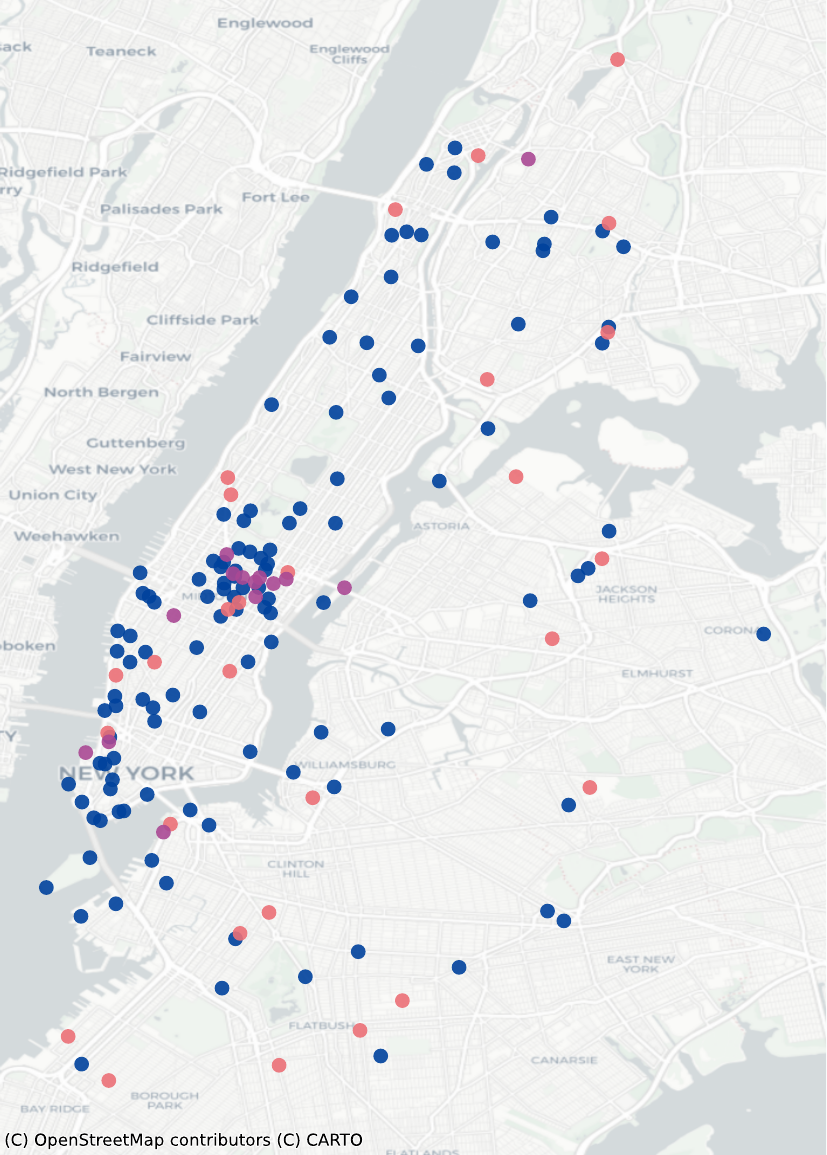}}\quad
  \subfloat[Drop-offs, 5-6 PM.]{\includegraphics[width=0.2\textwidth]{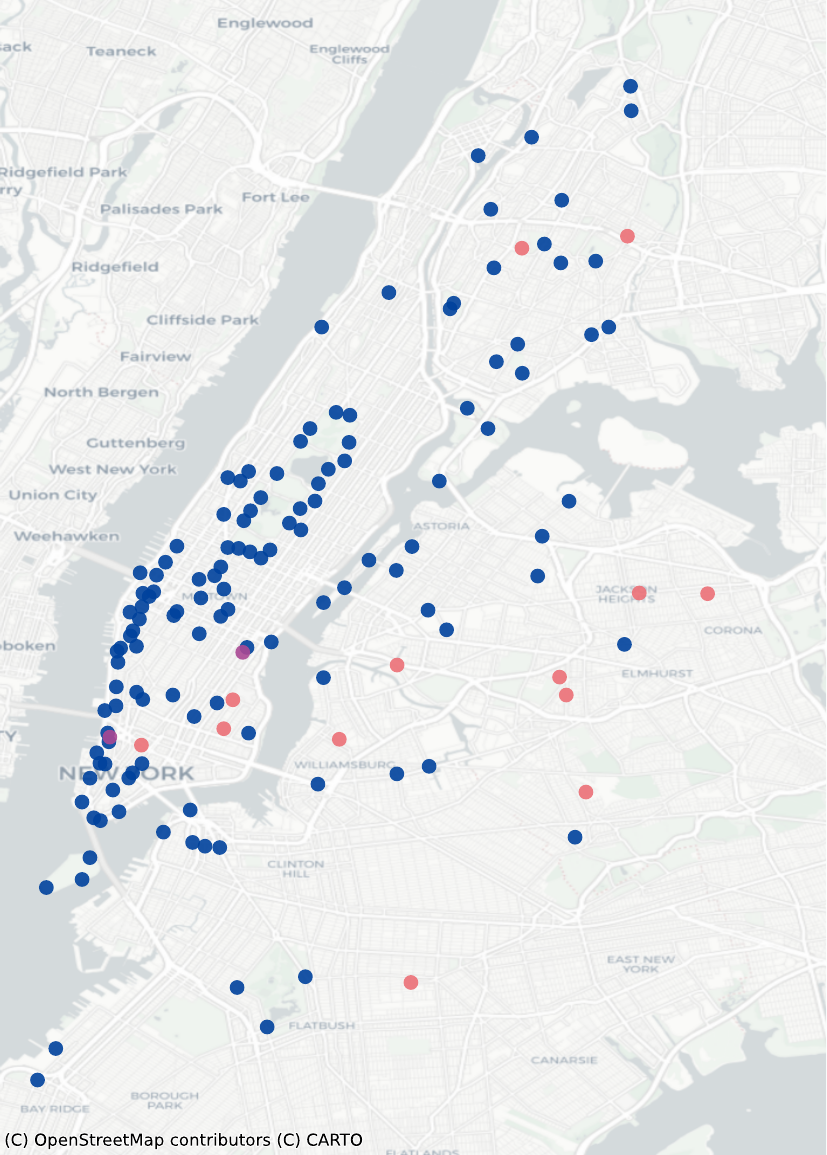}}\par
  \caption{Geographic distribution of CitiBike stations in categories 2, 3, and 4 for pick-ups (left) and drop-offs (right). The rows show 8-9 AM, 12-1 PM, and 5-6 PM, respectively.}
  \label{fig:station_categories_map}
\end{figure}
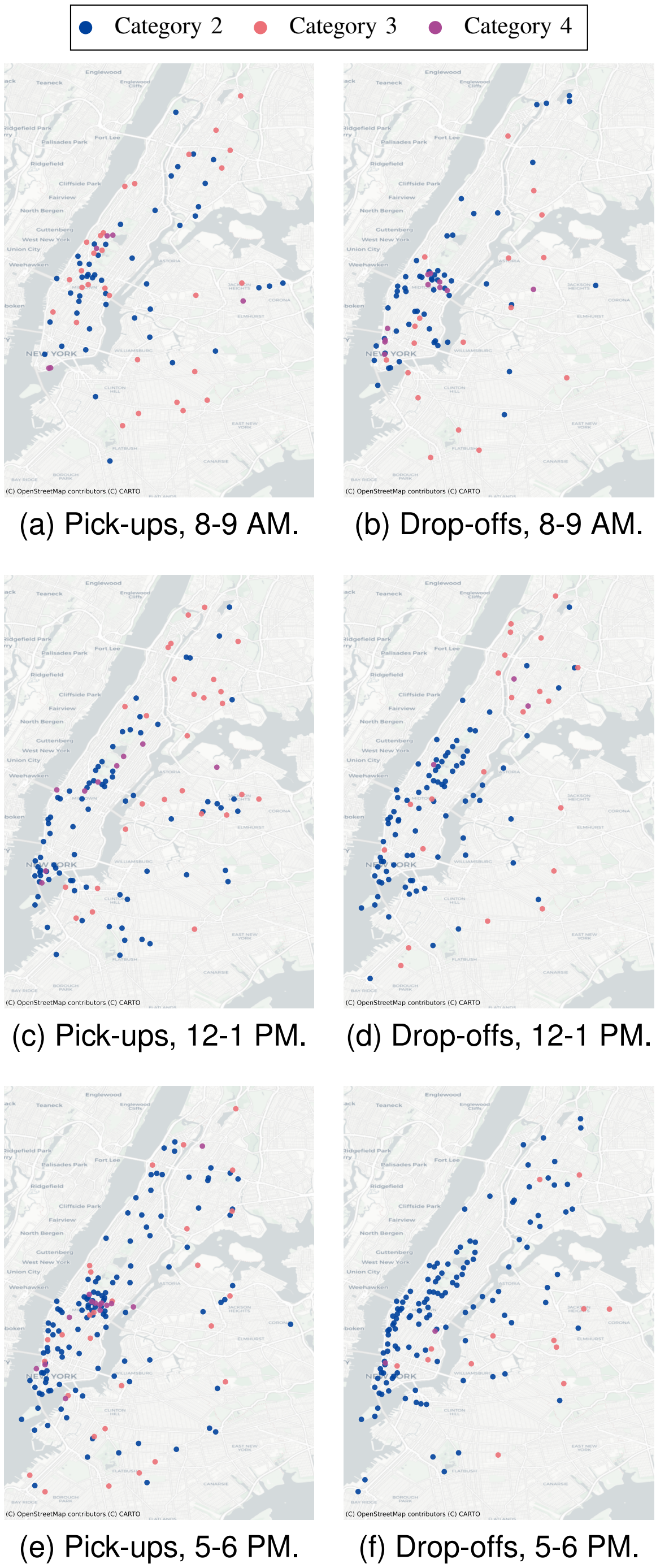

The additional analysis on Category 2 stations indicates that its prevalence is lower on November weekdays than on May weekdays, while weekends show lower morning and higher midday and evening shares than weekdays. 
Category 2 therefore persists beyond the main observation period, but its prevalence and station membership vary. Temperature, daylight, holidays, and trip purpose may contribute to these differences, although their individual effects were not assessed.
Furthermore, different cities, climates, or urban environments may exhibit different patterns of temporal stability, but the results here suggest that the demand burstiness is not a fixed property of specific stations.

\subsection{Spatial analysis}
\label{subsec:spatial_analysis}

Considering the geographical distribution of stations shown in Fig.~\ref{fig:station_categories_map} yields further insights: Category 2 and 4 stations are clustered in midtown Manhattan, while Category 3 stations are often at the edges of the served area in Queens and the Bronx. 
We identified four primary clusters of Category 2 stations:
\begin{enumerate}
  \item Midtown Manhattan, near Grand Central Station and the Rockefeller Center area, major transit and tourist zones.
  \item Lower Manhattan just south of the Financial District, near Battery Park and the downtown ferry terminals, another tourist-heavy area.
  \item Areas surrounding Central Park and along the Manhattan Waterfront Greenway bike lane, important leisure areas for residents and tourists.
  \item Downtown Brooklyn close to the Brooklyn Bridge, a major transportation hub on the Brooklyn side and a central business district.
\end{enumerate}
These locations correspond to high-density traffic and commercial activity areas, or recreational places along the city, causing the bursty usage patterns captured by the modified exponential model.

\begin{figure*}[t]
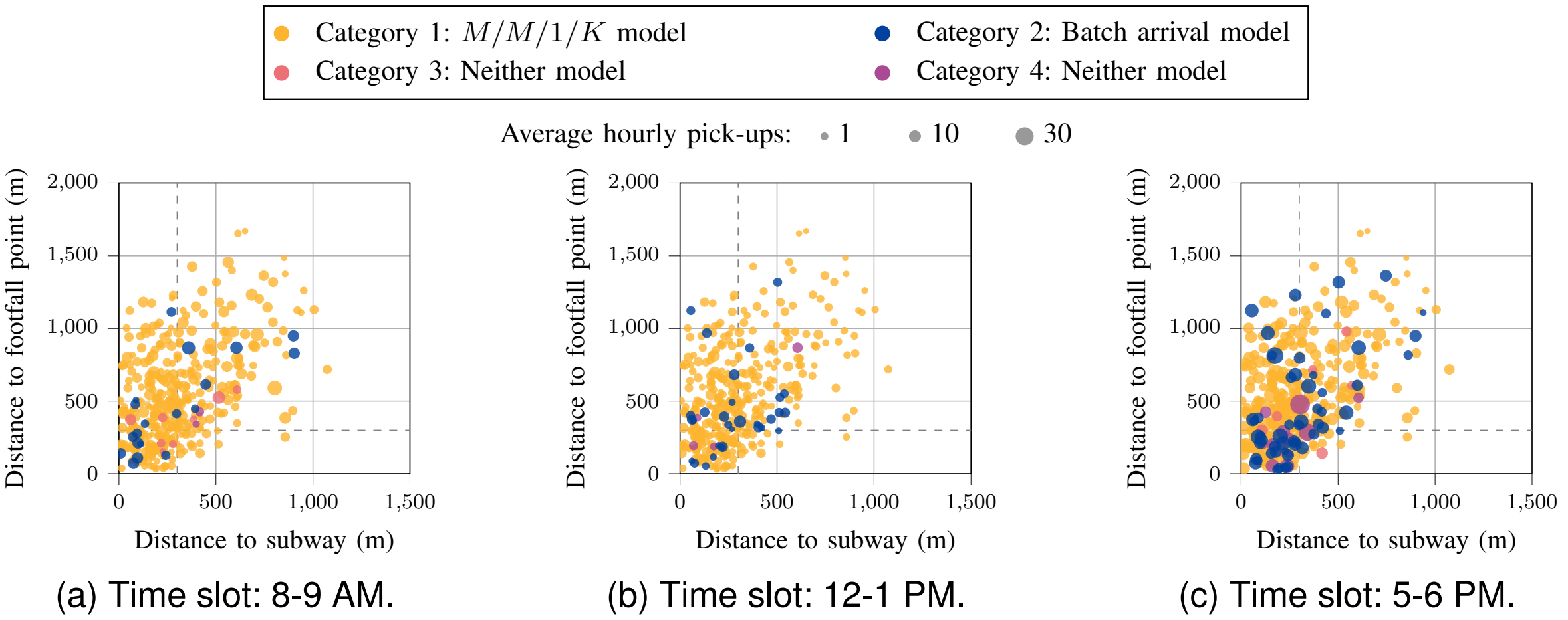

  \centering
    \begin{tikzpicture}

    \begin{axis}[
      hide axis,
      xmin=0, xmax=1,
      ymin=0, ymax=1,
      scale only axis,
      height=0pt,
      width=0pt,
      legend style={
        at={(0.5,0.5)},
        anchor=north,
        legend columns=2,
        column sep=2cm,
        font=\footnotesize,
        legend cell align=left,
        /tikz/every odd column/.append style={column sep=0.2cm},
        /tikz/every even column/.append style={column sep=1.8cm}
      },
      legend entries={Category 1: $M/M/1/K$ model, Category 2: Batch arrival model, Category 3: Neither model, Category 4: Neither model}
    ]
    \addlegendimage{only marks, mark=*, fill=color4, draw=color4, opacity=1}
    \addlegendimage{only marks, mark=*, fill=color1, draw=color1, opacity=1}
    \addlegendimage{only marks, mark=*, fill=color3, draw=color3, opacity=1}
    \addlegendimage{only marks, mark=*, fill=color2, draw=color2, opacity=1}
    \addplot [draw=none] coordinates {(0,0)};
    \end{axis}
    \end{tikzpicture}\\
  {\footnotesize Average hourly pick-ups:\quad \tikz[baseline=-.5ex]\fill[gray,opacity=.8] (0,0) circle[radius=1.122497pt];~1\qquad \tikz[baseline=-.5ex]\fill[gray,opacity=.8] (0,0) circle[radius=1.697056pt];~10\qquad \tikz[baseline=-.5ex]\fill[gray,opacity=.8] (0,0) circle[radius=2.545584pt];~30}\\[3pt]
   \subfloat[Time slot: 8-9 AM.]{\scalebox{0.75}{\input{plot/R1.2_subway_vs_poi_distance_8_9.tex}}}\hspace{0.05\textwidth}
   \subfloat[Time slot: 12-1 PM.]{\scalebox{0.75}{\input{plot/R1.2_subway_vs_poi_distance_12_13.tex}}}\hspace{0.05\textwidth}
   \subfloat[Time slot: 5-6 PM.]{\scalebox{0.75}{\input{plot/R1.2_subway_vs_poi_distance_17_18.tex}}}
  \caption{Distance to the nearest subway reference point (horizontal axis) and nearest selected DOT pedestrian-count point (vertical axis) for each classified station south of 59th Street and Central Park South on Manhattan Island. Colors indicate station categories, and circle size increases with average hourly observed pick-ups. Dashed lines mark the 300~m proximity threshold.}
  \label{fig:traffic_vs_subway_distance}
\end{figure*}

We next examine whether clustered pick-ups are associated with proximity to subway stops or to locations with high pedestrian activity.
To reduce differences in coverage between the two sets of reference points, we restrict the analysis to Manhattan Island south of 59th Street and Central Park South.
For each time slot, Fig.~\ref{fig:traffic_vs_subway_distance} plots each classified station by its distances to the nearest subway reference point and the nearest high-footfall location selected from the NYC Department of Transportation pedestrian counts.
Marker size indicates mean hourly pick-ups.
Category~2 stations generally have larger markers than Category~1 stations, suggesting an association between higher demand and deviation from the independent Poisson arrival model, as already seen in Sec.~\ref{subsec:ks_results}. 
Category 2 stations are not only present close to subway stations. Considering a reasonable walking threshold of $300$~m, shown as a dashed line in the plot, there is no clear distinction between categories on the two sides of the line, and short subway distances are also common among Category 1 stations. Proximity alone therefore does not distinguish the two patterns. Moreover, the pedestrian-count points provide incomplete coverage of busy destinations: distance from a selected point does not imply low pedestrian activity. These results are compatible with several contributors to clustered demand, including multimodal travel, commercial activity, and leisure trips.

To further investigate the specific role played by multimodal commuting in determining demand patterns, we also matched bike pick-ups with historical subway stop-time records from Subway Data NYC\footnote{Subway Data NYC, \url{https://subwaydata.nyc/}}. 
However, the spatial dispersion of bike stations around subway stops and the rapid succession of train arrivals made it difficult to identify a clear category-specific pattern. 
These factors limited our ability to assess the contribution of multimodal commuting and disentangle its effects from those of leisure activities and busy commercial corridors, and further study is required to capture these complex phenomena.

In summary, this clustering analysis reveals that while exponential inter-arrival times are consistent with the observations at most classified stations and time slots, there are some stations that do not exhibit the same behavior. Identifying the minority of cases that deviate, and particularly high-traffic stations in categories 2 and 4, helps identify where more detailed traffic models may be useful for rebalancing.

\subsection{Batch size and frequency analysis}
\label{subsec:batch_size_freq_analysis}

We then focus on the subset of Category 2 stations, i.e., those with demand patterns consistent with the batch arrival model defined in Section~\ref{subsec:batch_arrivals}.
As in the previous section, a batch is defined as a group of consecutive bike pick-up events at a station with each pair of successive pick-ups separated by less than 60~s.

\begin{figure}[t]
  \centering
  \subfloat[Pick-ups.]{\begin{tikzpicture}
\definecolor{darkgray176}{RGB}{176,176,176}
\begin{axis}[
tick align=outside,
tick pos=left,
font=\footnotesize,
width=\fwhalf,
height=\fwhalf,
xtick style={color=black},
ytick style={color=black},
legend cell align=left,
legend style={at={(0.5,-0.28)},anchor=north,legend columns=2,font=\scriptsize,draw=none},
scaled ticks=false,
x grid style={darkgray176},
y grid style={darkgray176},
xmajorgrids,
ymajorgrids,
font=\scriptsize,
xmin=0.5,xmax=6.5,ymin=0,ymax=100,
xtick={1,2,3,4,5,6},
xticklabels={1,2,3,4,5,6+},
ytick={0,25,50,75,100},
xlabel={Batch size},
ylabel={Batches (\%)},
legend style={at={(0.98,0.98)},anchor=north east,legend columns=1,font=\scriptsize,draw=none}
]
\path[fill=color1] (axis cs:0.645,0) rectangle (axis cs:0.875,70.96397687);
\path[fill=color1] (axis cs:1.645,0) rectangle (axis cs:1.875,18.06992413);
\path[fill=color1] (axis cs:2.645,0) rectangle (axis cs:2.875,5.936654464);
\path[fill=color1] (axis cs:3.645,0) rectangle (axis cs:3.875,2.366173272);
\path[fill=color1] (axis cs:4.645,0) rectangle (axis cs:4.875,1.236139848);
\path[fill=color1] (axis cs:5.645,0) rectangle (axis cs:5.875,1.427131413);
\addlegendimage{area legend,draw=none,fill=color1}
\addlegendentry{8--9 AM}
\path[fill=color2] (axis cs:0.885,0) rectangle (axis cs:1.115,75.44251743);
\path[fill=color2] (axis cs:1.885,0) rectangle (axis cs:2.115,17.10173431);
\path[fill=color2] (axis cs:2.885,0) rectangle (axis cs:3.115,4.465403183);
\path[fill=color2] (axis cs:3.885,0) rectangle (axis cs:4.115,1.604684427);
\path[fill=color2] (axis cs:4.885,0) rectangle (axis cs:5.115,0.800107277);
\path[fill=color2] (axis cs:5.885,0) rectangle (axis cs:6.115,0.5855533703);
\addlegendimage{area legend,draw=none,fill=color2}
\addlegendentry{12--1 PM}
\path[fill=color4] (axis cs:1.125,0) rectangle (axis cs:1.355,63.83209698);
\path[fill=color4] (axis cs:2.125,0) rectangle (axis cs:2.355,20.57831801);
\path[fill=color4] (axis cs:3.125,0) rectangle (axis cs:3.355,7.724065332);
\path[fill=color4] (axis cs:4.125,0) rectangle (axis cs:4.355,3.52977943);
\path[fill=color4] (axis cs:5.125,0) rectangle (axis cs:5.355,1.810944619);
\path[fill=color4] (axis cs:6.125,0) rectangle (axis cs:6.355,2.524795631);
\addlegendimage{area legend,draw=none,fill=color4}
\addlegendentry{5--6 PM}
\end{axis}
\end{tikzpicture}}\hfill
  \subfloat[Drop-offs.]{\begin{tikzpicture}
\definecolor{darkgray176}{RGB}{176,176,176}
\begin{axis}[
tick align=outside,
tick pos=left,
font=\footnotesize,
width=\fwhalf,
height=\fwhalf,
xtick style={color=black},
ytick style={color=black},
legend cell align=left,
legend style={at={(0.5,-0.28)},anchor=north,legend columns=2,font=\scriptsize,draw=none},
scaled ticks=false,
x grid style={darkgray176},
y grid style={darkgray176},
xmajorgrids,
ymajorgrids,
font=\scriptsize,
xmin=0.5,xmax=6.5,ymin=0,ymax=100,
xtick={1,2,3,4,5,6},
xticklabels={1,2,3,4,5,6+},
ytick={0,25,50,75,100},
xlabel={Batch size},
ylabel={Batches (\%)},
legend style={at={(0.98,0.98)},anchor=north east,legend columns=1,font=\scriptsize,draw=none}
]
\path[fill=color1] (axis cs:0.645,0) rectangle (axis cs:0.875,67.6624964);
\path[fill=color1] (axis cs:1.645,0) rectangle (axis cs:1.875,19.49597354);
\path[fill=color1] (axis cs:2.645,0) rectangle (axis cs:2.875,6.801840667);
\path[fill=color1] (axis cs:3.645,0) rectangle (axis cs:3.875,3.030629853);
\path[fill=color1] (axis cs:4.645,0) rectangle (axis cs:4.875,1.416450963);
\path[fill=color1] (axis cs:5.645,0) rectangle (axis cs:5.875,1.592608571);
\addlegendimage{area legend,draw=none,fill=color1}
\addlegendentry{8--9 AM}
\path[fill=color2] (axis cs:0.885,0) rectangle (axis cs:1.115,72.31308411);
\path[fill=color2] (axis cs:1.885,0) rectangle (axis cs:2.115,18.72251237);
\path[fill=color2] (axis cs:2.885,0) rectangle (axis cs:3.115,5.298240792);
\path[fill=color2] (axis cs:3.885,0) rectangle (axis cs:4.115,2.04095657);
\path[fill=color2] (axis cs:4.885,0) rectangle (axis cs:5.115,0.8280648708);
\path[fill=color2] (axis cs:5.885,0) rectangle (axis cs:6.115,0.7971412864);
\addlegendimage{area legend,draw=none,fill=color2}
\addlegendentry{12--1 PM}
\path[fill=color4] (axis cs:1.125,0) rectangle (axis cs:1.355,65.13557203);
\path[fill=color4] (axis cs:2.125,0) rectangle (axis cs:2.355,20.39070363);
\path[fill=color4] (axis cs:3.125,0) rectangle (axis cs:3.355,7.620398329);
\path[fill=color4] (axis cs:4.125,0) rectangle (axis cs:4.355,3.312288407);
\path[fill=color4] (axis cs:5.125,0) rectangle (axis cs:5.355,1.60581938);
\path[fill=color4] (axis cs:6.125,0) rectangle (axis cs:6.355,1.935218227);
\addlegendimage{area legend,draw=none,fill=color4}
\addlegendentry{5--6 PM}
\end{axis}
\end{tikzpicture}}
  \caption{Batch size distributions at Category 2 stations for pick-ups (a) and drop-offs (b). Consecutive events less than $60$~s apart form a batch. Single events count as batches of size one, and $6+$ groups all sizes of six or more.}
  \label{fig:batch_size_distribution}
\end{figure}
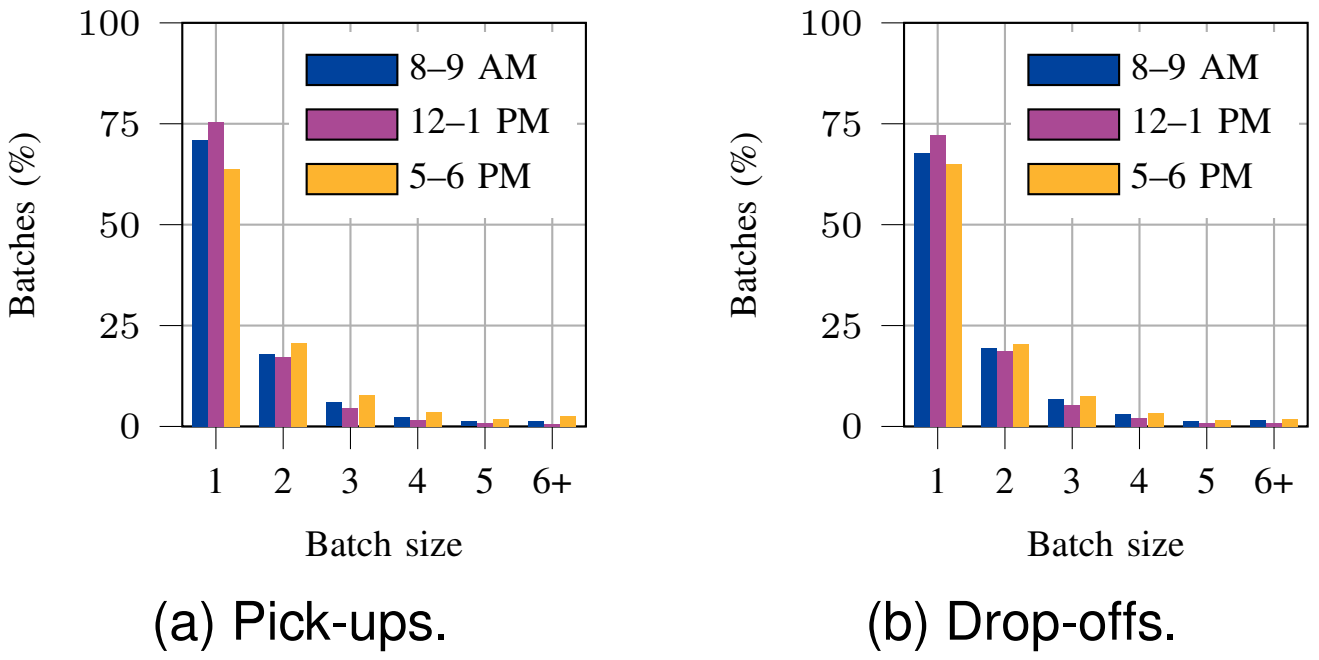

Fig.~\ref{fig:batch_size_distribution} shows the histogram of the number of consecutive events for each time slot.
As might be expected, the majority of pick-up events are individual, but about a third of cases consist of batches with multiple users. Both directions have the largest proportion of individual events at midday, while multi-user batches are most frequent in the evening.

Although multi-user batches are a minority of sequences, they contain $45$--$63\%$ of \gls{pu} events and $50$--$60\%$ of \gls{do} events, as shown in Table~\ref{tab:batch_sequences}, because each multi-user batch contributes several users to the total. Therefore, when modeling traffic at Category 2 stations, it is crucial to incorporate both the frequency of batch arrivals and the batch size distribution.

\begin{table}[t]
\centering
\caption{Multi-user batches at Category 2 stations. Percentages use all batches (including single events) and all users in the corresponding direction and time slot, respectively.}\label{tab:batch_sequences}
\scriptsize
\begin{tabular}{llcc}
\toprule
Time slot & Events & Batches with at least $2$ users & Users in batches\\
\midrule
8--9 AM & PU & $29.0\%$ & $53.3\%$\\
 & DO & $32.3\%$ & $57.5\%$\\
12--1 PM & PU & $24.6\%$ & $45.3\%$\\
 & DO & $27.7\%$ & $49.7\%$\\
5--6 PM & PU & $36.2\%$ & $62.8\%$\\
 & DO & $34.9\%$ & $60.5\%$\\
\bottomrule
\end{tabular}
\end{table}

\begin{figure}[t]
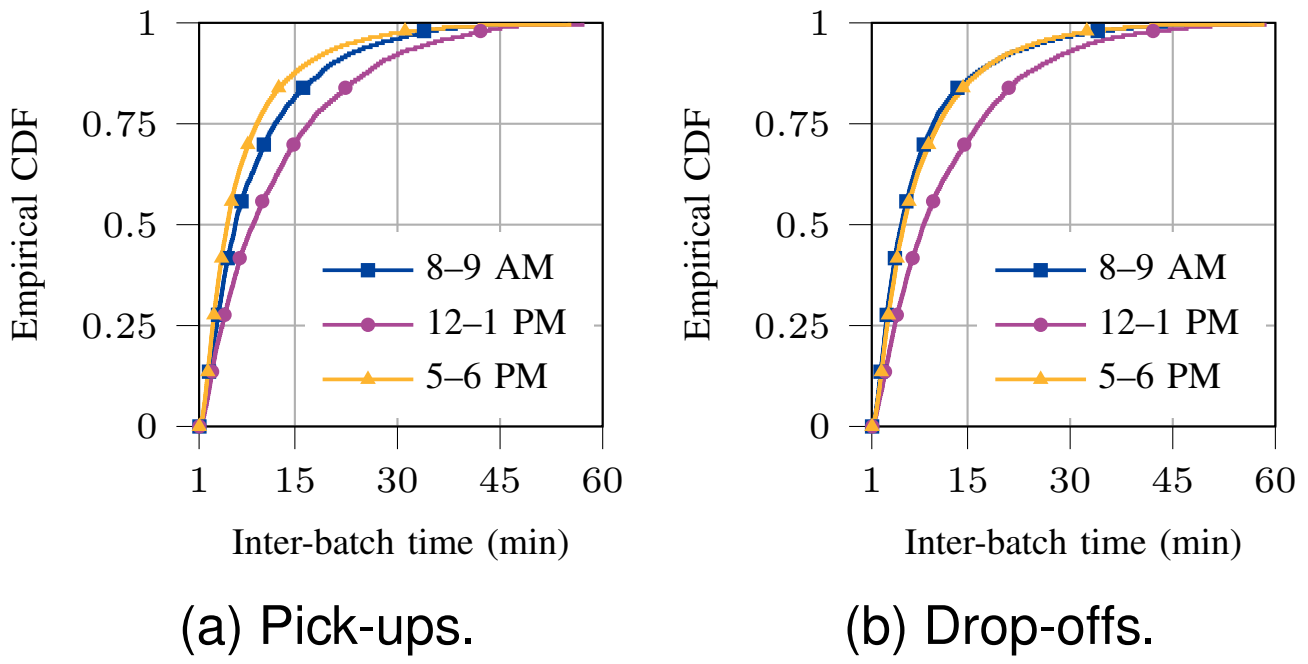

  \centering
  \subfloat[Pick-ups.]{\input{plot/inter_batch_times_cdf_pickup.tex}}\hfill
  \subfloat[Drop-offs.]{\input{plot/inter_batch_times_cdf_dropoff.tex}}
  \caption{Empirical cumulative distributions of inter-batch times at Category 2 stations for pick-ups (a) and drop-offs (b). Intervals are measured between the starts of consecutive multi-user batches.}
  \label{fig:inter_batch_times_cdf}
\end{figure}

The inter-batch times, defined as the time between the start of two consecutive batches with at least 2 users, were also analyzed for the three time slots.
Fig.~\ref{fig:inter_batch_times_cdf} shows the \gls{cdf} of inter-batch times for each time slot. For pick-ups, the mean intervals are $9.2$, $12.2$, and $7.6$ minutes in the morning, midday, and evening slots, respectively; for drop-offs, they are $8.1$, $11.9$, and $8.4$ minutes.
This finding is consistent with the earlier observation that the rush hours have a higher prevalence of batch pick-ups and drop-offs, whereas the off-peak midday hour sees batches occurring more infrequently.

It should be noted, however, that these results serve as a general overview rather than a station-specific model.
The inter-batch time distribution for any individual station can vary substantially depending on that station's location, overall demand level, and its user base.

\begin{figure}[t]
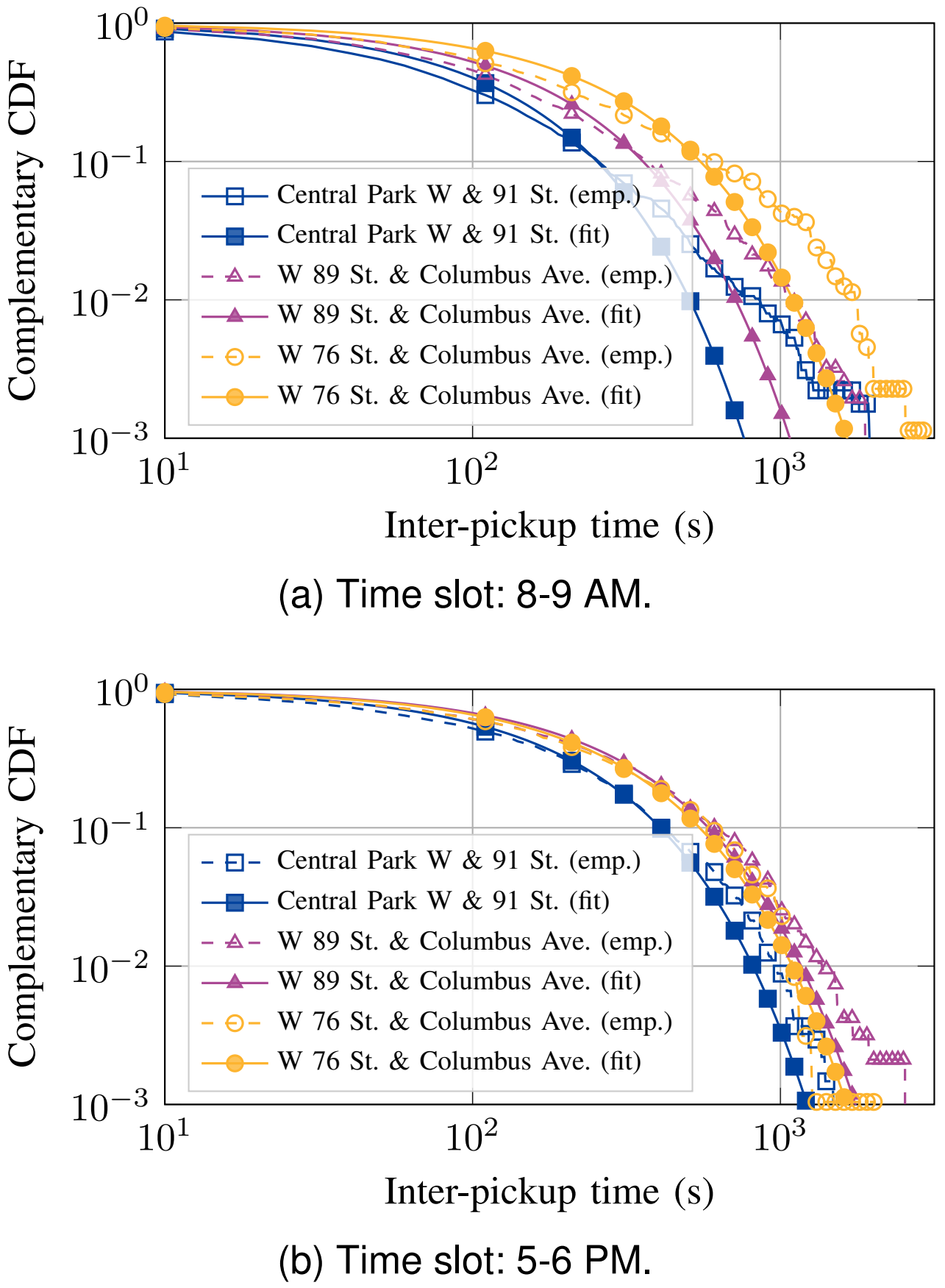

  \centering
      \subfloat[Time slot: 8-9 AM.\label{subfig:pareto_8_9}]{
    \input{plot/exponential_cdf_8_9.tex}}\\
    \subfloat[Time slot: 5-6 PM.\label{subfig:pareto_17_18}]{
    \input{plot/exponential_cdf_17_18.tex}}
  \caption{Complementary cumulative distributions of inter-pick-up times and fitted exponential curves for three stations in the morning (a) and evening (b). The stations belong to Category 4 for morning pick-ups.}
  \label{fig:exponential_cdf_comparison}
\end{figure}

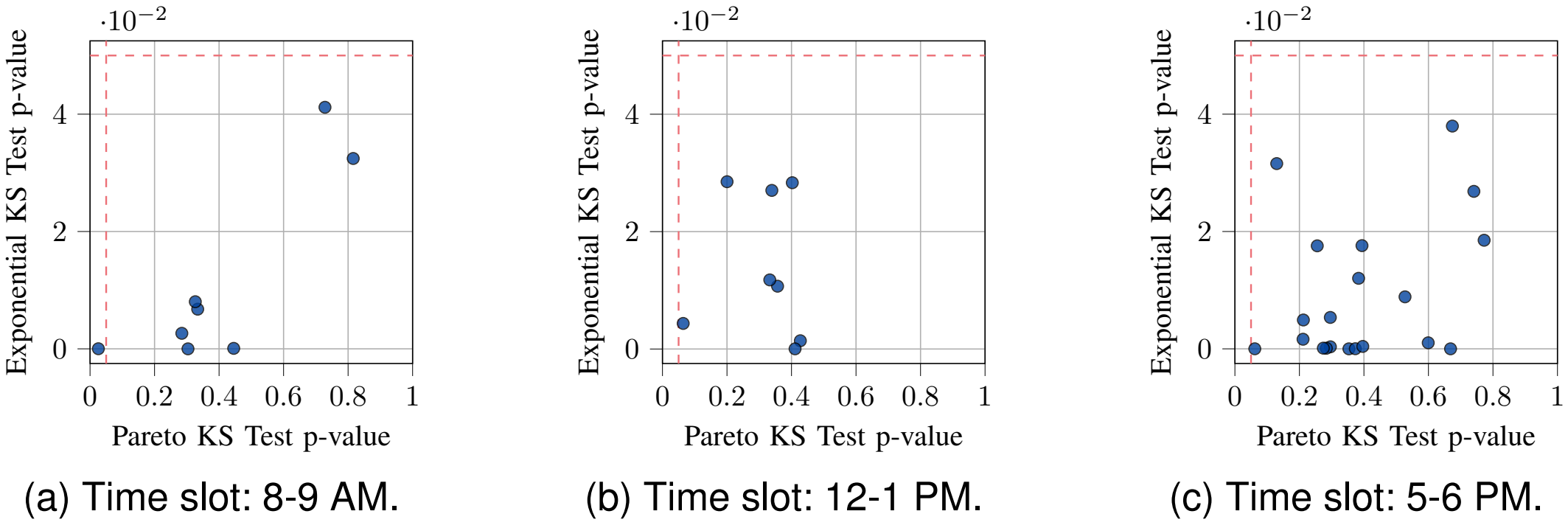
\begin{figure*}[t]
  \centering
    \subfloat[Time slot: 8-9 AM.]{
    \scalebox{0.75}{
\begin{tikzpicture}

\definecolor{darkgray176}{RGB}{176,176,176}

\begin{axis}[
tick align=outside,
tick pos=left,
width=\fwthree,
height=\fwthree,
x grid style={darkgray176},
xlabel={Pareto KS Test p-value},
xmajorgrids,
xmin=0, xmax=1,
xtick style={color=black},
y grid style={darkgray176},
ylabel={Exponential KS Test p-value},
ymajorgrids,
ymin=-0.00249997570067848, ymax=0.0524999988428895,
ytick style={color=black}
]
\addplot [draw=black, fill=color1, mark=*, only marks, opacity=0.8]
table{%
x  y
0.284556870204427 0.002645598675732
0.728320864150819 0.0411740841079436
0.445384593012546 7.96389979289589e-05
0.333733062167811 0.006759945446641
0.303601347351998 2.31422109693631e-08
0.326287896386734 0.0080324266596553
0.0258028270954821 1.77187108121578e-05
0.815884052156985 0.0324463752768973
};
\addplot [semithick, color3, dashed]
table {%
0 0.05
1 0.05
};
\addplot [semithick, color3, dashed]
table {%
0.05 -0.00249997570067848
0.05 0.0524999988428895
};
\end{axis}

\end{tikzpicture}}}\hspace{0.05\textwidth}
    \subfloat[Time slot: 12-1 PM.]{
    \scalebox{0.75}{
\begin{tikzpicture}

\definecolor{darkgray176}{RGB}{176,176,176}

\begin{axis}[
tick align=outside,
tick pos=left,
width=\fwthree,
height=\fwthree,
x grid style={darkgray176},
xlabel={Pareto KS Test p-value},
xmajorgrids,
xmin=0, xmax=1,
xtick style={color=black},
y grid style={darkgray176},
ylabel={Exponential KS Test p-value},
ymajorgrids,
ymin=-0.002469574723646, ymax=0.0524985511773165,
ytick style={color=black}
]
\addplot [draw=black, fill=color1, mark=*, only marks, opacity=0.8]
table{%
x  y
0.35679491543673 0.0107004021218356
0.40244535503179 0.0283317464691415
0.42740428121285 0.0014072289058624
0.332699251868359 0.0117743219547593
0.411005463526698 2.89764536704796e-05
0.06417013838434 0.0043571583270032
0.339042172188518 0.027019567172563
0.200215040486241 0.0285019072524507
};
\addplot [semithick, color3, dashed]
table {%
0 0.05
1 0.05
};
\addplot [semithick, color3, dashed]
table {%
0.05 -0.002469574723646
0.05 0.0524985511773165
};
\end{axis}

\end{tikzpicture}}}\hspace{0.05\textwidth}
    \subfloat[Time slot: 5-6 PM.]{
    \scalebox{0.75}{
\begin{tikzpicture}

\definecolor{darkgray176}{RGB}{176,176,176}

\begin{axis}[
tick align=outside,
tick pos=left,
width=\fwthree,
height=\fwthree,
x grid style={darkgray176},
xlabel={Pareto KS Test p-value},
xmajorgrids,
xmin=0, xmax=1,
xtick style={color=black},
y grid style={darkgray176},
ylabel={Exponential KS Test p-value},
ymajorgrids,
ymin=-0.00249990841495161, ymax=0.0524999956388072,
ytick style={color=black}
]
\addplot [draw=black, fill=color1, mark=*, only marks, opacity=0.8]
table{%
x  y
0.295998891668992 0.000344865021866
0.527378011892947 0.0088647387168325
0.353389734839827 8.72238556128489e-08
0.772623008701132 0.0185114539572359
0.383450017795618 0.012020873418277
0.599329720157865 0.0010269631769831
0.255282419123464 0.0175593666056718
0.295791048137165 0.005352941043812
0.283515249368193 0.0001005834585149
0.39396473551329 0.0175916726907483
0.373273040719418 2.05177388251593e-05
0.668516020251337 2.86617665830555e-06
0.396435346369855 0.0004121930458787
0.061695936677001 8.445120507682e-06
0.212245577175689 0.0049188882084957
0.740847731659804 0.0268421176936639
0.274136881769089 0.000116233019631
0.674212876272069 0.0379705781311464
0.211250541613674 0.0016361500145614
0.129627726418145 0.0315780183231528
};
\addplot [semithick, color3, dashed]
table {%
0 0.05
1 0.05
};
\addplot [semithick, color3, dashed]
table {%
0.05 -0.00249990841495161
0.05 0.0524999956388072
};
\end{axis}

\end{tikzpicture}}}
  \caption{Comparison of Pareto and exponential distribution mean cross-validated $p$-values for Category 4 pick-up stations across different time slots.
  The dashed line indicates the significance threshold of $0.05$ for the \gls{ks} test.
  The p-value for the Exponential fit cannot be higher than 0.05, by the definition of Category 4 stations reported in Table~\ref{tab:ks_categories}.}
  \label{fig:pareto_vs_exponential_cat1}
\end{figure*}

\subsection{Category 4 stations and the Pareto model}
\label{subsec:pareto_cat1}

The analysis above revealed that a small number of station processes (Category 4) deviate from exponential inter-arrival times in both the original and modified samples. We now focus on pick-ups in this category. Although there are very few stations in this category, their median traffic exceeds that of Category 1 stations in each time slot, and are thus particularly interesting for rebalancing. The observation of the empirical \glspl{cdf} of inter-arrival times for these stations showed a substantial probability of very long gaps between events.
For example, Fig.~\ref{fig:exponential_cdf_comparison} shows the survival function (i.e., the complementary \gls{cdf}) of inter-arrival times for \gls{pu} events in a selection of stations in the Upper West Side, along with the fitted exponential distribution. The three stations are located at Central Park West \& W 91 St., W 89 St. \& Columbus Ave., and W 76 St. \& Columbus Ave. The plots are shown in logarithmic scale on both axes: the exponential survival function is concave, while a Pareto-like distribution would show a linear trend in this kind of plot.
All considered stations belong to Category 4 in the 8-9 AM period, and as Fig.~\ref{subfig:pareto_8_9} shows, their tails degrade linearly in the log-log plot, suggesting a heavier tail than the exponential fit over the observed range. On the other hand, all three stations belong to Category 1 in the 5-6 PM period, and Fig.~\ref{subfig:pareto_17_18} shows a closer fit for the exponential distribution.

We thus consider the $M/\text{Par}/1/K$ model from Sec.~\ref{subsec:pareto_distribution} to model Category 4 stations.
Indeed, heavy-tailed Pareto models have been successfully used in other domains to describe analogous low-frequency, high-variability event timing where exponential models fail \cite{Hanafy2020}.  To assess the Pareto fit, we applied the same $k$-fold \gls{ks} procedure described earlier in Sec.~\ref{subsec:ks_test} to positive inter-arrival times, fitting the shape, location, and scale parameters on the training folds.
The results for the three considered time slots are shown in Fig.~\ref{fig:pareto_vs_exponential_cat1}: $5$ of $6$ stations in the morning, all $9$ at midday, and $13$ of $14$ in the evening have mean Pareto p-values above $0.05$.
The \gls{ks} test $p$-values for the Pareto fit are generally higher than those for the exponential fit, supporting the Pareto distribution as a candidate model for these stations.
Most Category 4 pick-up stations are thus consistent with the fitted Pareto distribution under the adopted criterion, although this does not by itself establish its accuracy for predicting service failures.

These results reinforce the need for tailored modeling approaches for different station categories, as the underlying demand patterns can vary significantly.
Traditional Markov assumptions with exponential inter-arrival times can underestimate the probability of extended downtime at these stations, potentially leading to over-optimistic reliability assessments.
We address this modeling challenge using the method introduced in Sec.~\ref{subsec:pareto_distribution}, which provides an \gls{mcmc} reliability estimation framework tailored for heavy-tailed inter-arrival processes.

\section{Rebalancing Impact}
\label{sec:results}

In this section, we consider two representative case studies: the FDR Drive \& E 35 St. station, which includes 83 bike stalls and is located in the Murray Hill neighborhood, and the West 89th St. \& Columbus Ave. station, with 39 stalls, located in the Upper West Side. 
At the Murray Hill stations, pick-ups are Category 2 in all three slots, and drop-offs are Category 1 in the morning and Category 2 thereafter. At the Upper West Side station, morning pick-ups are Category 4 and morning drop-offs are Category 2.
To limit the influence of rare outliers, we fit the batch-size distributions using sizes up to 10. Across the station and time slots shown in the rebalancing figures, only $0.48\%$ of the observed \gls{pu} and \gls{do} batches exceeded 10.

\subsection{Murray Hill station}
\label{subsec:murray}

\begin{figure}[t]
    \centering
\begin{tikzpicture}

\definecolor{darkgray176}{RGB}{176,176,176}
\definecolor{gray}{RGB}{128,128,128}
\definecolor{lightgray204}{RGB}{204,204,204}

\begin{axis}[
grid style={opacity=0.6},
height=\fheight,
legend cell align={left},
legend style={
  font=\footnotesize,
  fill opacity=0.8,
  draw opacity=1,
  text opacity=1,
  at={(0.03,0.97)},
  anchor=north west,
  draw=lightgray204
},
tick align=outside,
tick pos=left,
width=\fwidth,
x grid style={darkgray176},
xlabel={Time of day},
xmajorgrids,
xmin=0, xmax=1440,
xtick style={color=black},
xtick={0,360,720,1080,1440},
xticklabel style={rotate=45.0,anchor=east},
xticklabels={0:00,6:00,12:00,18:00,0:00},
y grid style={darkgray176},
ylabel={Average users / 60 minutes},
ymajorgrids,
ymin=0, ymax=43.8019672131148,
ytick style={color=black}
]
\path [draw=gray, fill=gray, opacity=0.4]
(axis cs:480,43.8019672131148)
--(axis cs:480,0)
--(axis cs:540,0)
--(axis cs:540,43.8019672131148)
--(axis cs:540,43.8019672131148)
--(axis cs:480,43.8019672131148)
--cycle;

\path [draw=gray, fill=gray, opacity=0.4]
(axis cs:720,43.8019672131148)
--(axis cs:720,0)
--(axis cs:780,0)
--(axis cs:780,43.8019672131148)
--(axis cs:780,43.8019672131148)
--(axis cs:720,43.8019672131148)
--cycle;

\path [draw=gray, fill=gray, opacity=0.4]
(axis cs:1020,43.8019672131148)
--(axis cs:1020,0)
--(axis cs:1080,0)
--(axis cs:1080,43.8019672131148)
--(axis cs:1080,43.8019672131148)
--(axis cs:1020,43.8019672131148)
--cycle;

\addplot [semithick, color1, mark=square*, mark size=2, mark options={solid}]
table {%
0 1.84444444444444
60 1.54166666666667
120 1.10526315789474
180 1.11764705882353
240 1.63636363636364
300 2.26530612244898
360 4.22413793103448
420 6.89655172413793
480 8.36507936507937
540 6.875
600 5.04761904761905
660 5.46153846153846
720 6.17460317460317
780 6.88888888888889
840 11.1060606060606
900 14.7076923076923
960 35.046875
1020 40.5573770491803
1080 25.1147540983607
1140 15.672131147541
1200 8.90476190476191
1260 6.171875
1320 4.0327868852459
1380 3.07843137254902
1440 1.84444444444444
};
\addlegendentry{Drop-offs}
\addplot [semithick, color4, mark=*, mark size=2, mark options={solid}]
table {%
0 1.45714285714286
60 1.36842105263158
120 1.15384615384615
180 1
240 1.1
300 1.25925925925926
360 18.1
420 13.4655172413793
480 21.3174603174603
540 10.09375
600 5.984375
660 5.46153846153846
720 6.25
780 7.546875
840 8.90909090909091
900 11.9230769230769
960 17.046875
1020 25.7868852459016
1080 24.2295081967213
1140 17.327868852459
1200 9.9375
1260 5.078125
1320 3.17857142857143
1380 2.41818181818182
1440 1.45714285714286
};
\addlegendentry{Pick-ups}
\end{axis}

\end{tikzpicture}
    \caption{Murray Hill station demand pattern.}
    \label{fig:arr_dep_station}
\end{figure}
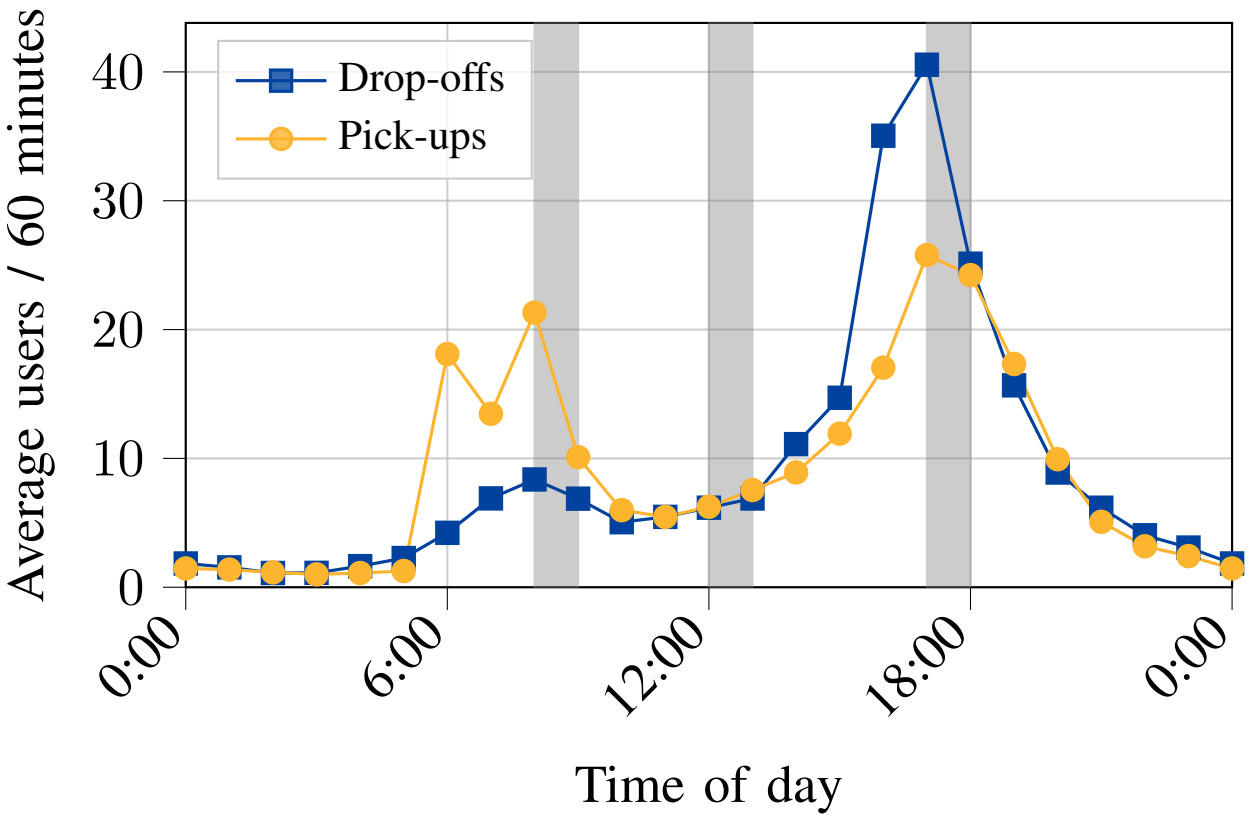

\begin{table}[t]
\centering
\caption{FDR Drive \& E 35 St. station parameters.}\label{tab:parameters}
\small
\setlength{\tabcolsep}{3pt}
\resizebox{\columnwidth}{!}{\begin{tabular}{lcccccccc}
\toprule
 & \multicolumn{2}{c}{Events/h} & \multicolumn{2}{c}{Inter-batch time (min)} & \multicolumn{2}{c}{Users per batch} & \multicolumn{2}{c}{Category}\\
\cmidrule(lr){2-3}\cmidrule(lr){4-5}\cmidrule(lr){6-7}\cmidrule(lr){8-9}
Time slot & PU & DO & PU & DO & PU & DO & PU & DO \\
\midrule
8--9 AM & 21.32 & 8.37 & 10.94 & 20.02 & 1.92 & 1.16 & 2 & 1\\
12--1 PM & 6.25 & 6.17 & 17.79 & 21.23 & 1.18 & 1.20 & 2 & 2\\
5--6 PM & 25.79 & 40.56 & 8.46 & 5.98 & 1.69 & 2.01 & 2 & 2\\
\bottomrule
\end{tabular}}
\end{table}

We applied the model described in Sec.~\ref{subsec:batch_arrivals} to the Murray Hill station, located next to the East 34th Street ferry terminal. The demand pattern for the station is shown in Fig.~\ref{fig:arr_dep_station}, with two clear rush hour peaks.
As shown in Table~\ref{tab:parameters}, which reports the station's parameters as extracted from the dataset, the average hourly number of users served indicates significant spikes during rush hours around 8 AM and 5 PM, while activity is lower in the 12-1 PM period.
In the morning slot, the number of pick-ups at the station is higher than the number of drop-offs, whereas in the afternoon the reverse pattern is observed. 
For each direction,
the reported mean batch size is computed from the fitted distribution, including individual events. Hourly counts are averaged over days with at least one event in the corresponding direction and time slot.

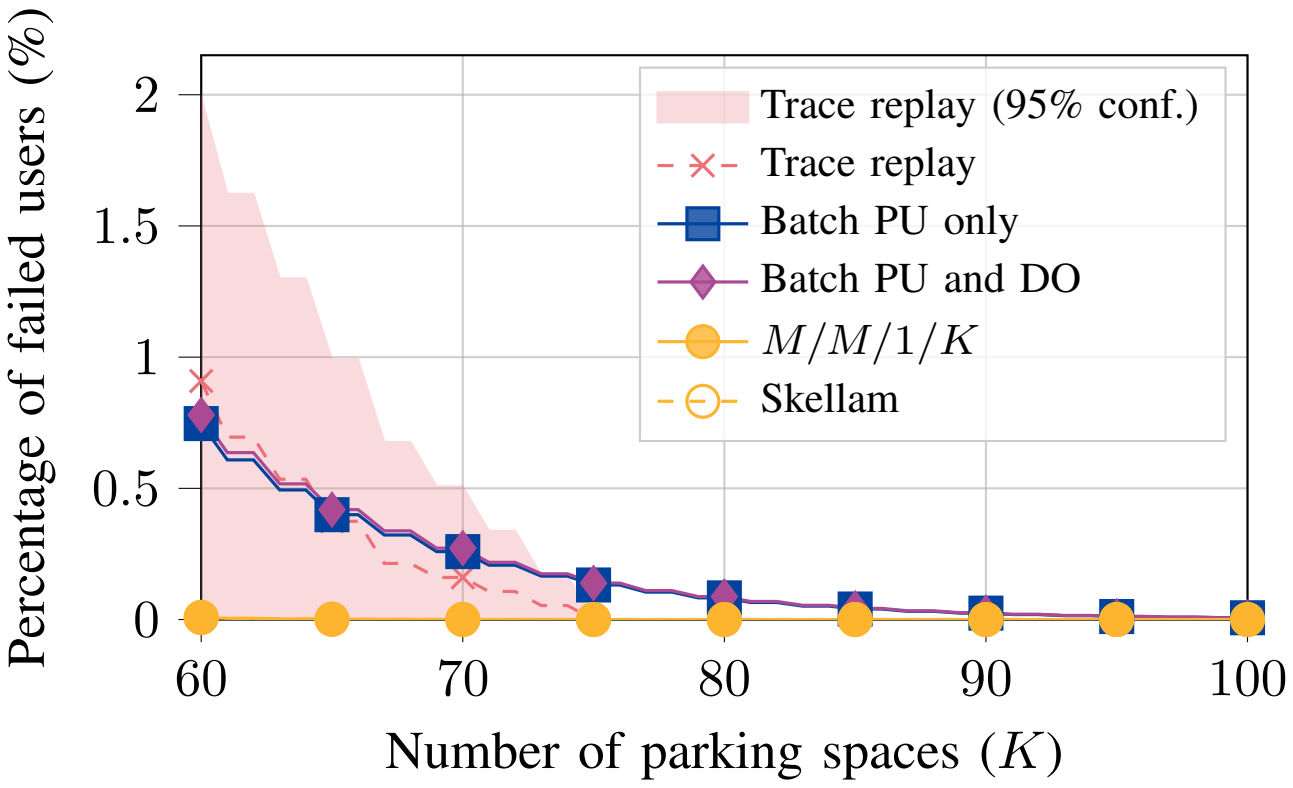
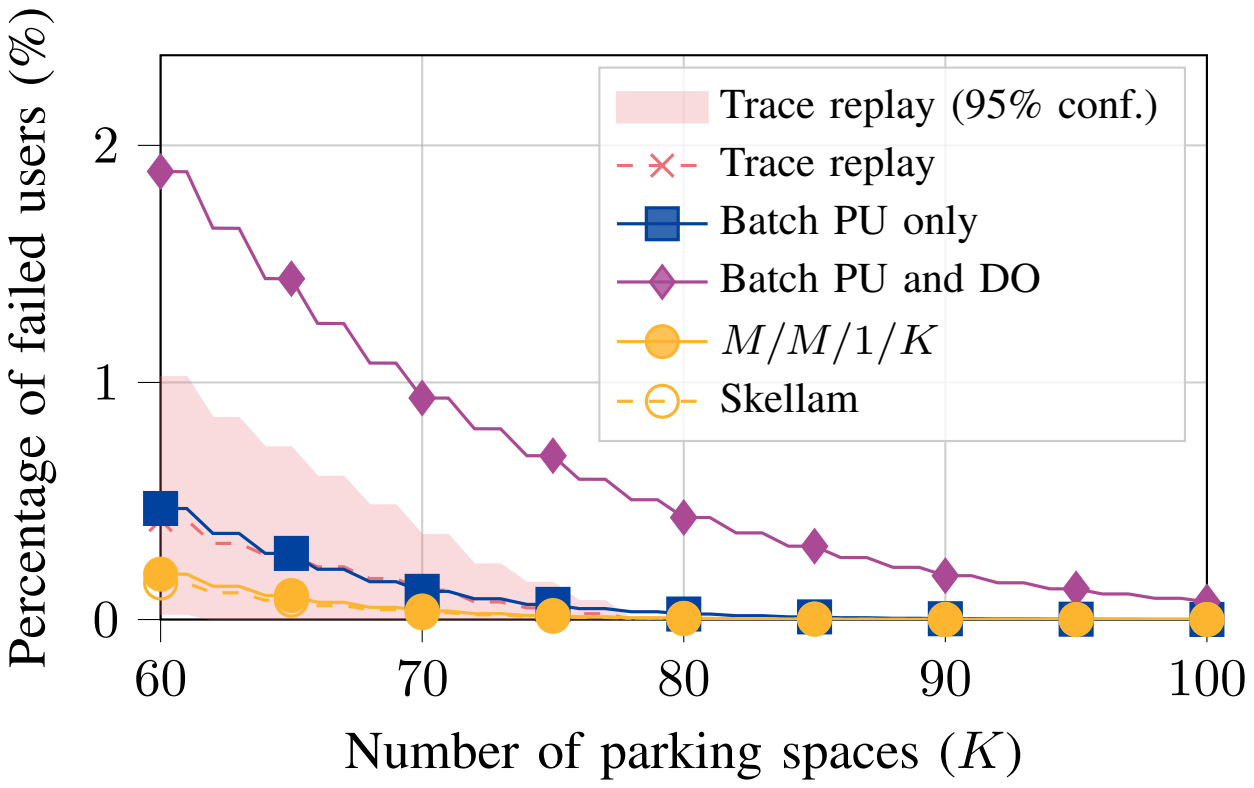
\begin{figure*}[t]
    \centering
      \subfloat[Time slot: 8-9 AM.\label{subfig:station_vs_n_8}]
      {
\begin{tikzpicture}

\definecolor{darkgray176}{RGB}{176,176,176}
\definecolor{lightgray204}{RGB}{204,204,204}

\begin{axis}[
grid style={opacity=0.6},
height=\fheight,
legend cell align={left},
legend style={font=\footnotesize, fill opacity=0.8, draw opacity=1, text opacity=1, draw=lightgray204},
tick align=outside,
tick pos=left,
width=\fwidth,
x grid style={darkgray176},
xlabel={Number of parking spaces (\(\displaystyle K\))},
xmajorgrids,
xmin=60, xmax=100,
xtick style={color=black},
y grid style={darkgray176},
ylabel={Percentage of failed users (\%)},
ymajorgrids,
ymin=0, ymax=2.15053586336856,
ytick style={color=black}
]
\path [draw=color3, fill=color3, opacity=0.25]
(axis cs:60,1.99123691052644)
--(axis cs:60,0.055277633551367)
--(axis cs:61,0)
--(axis cs:62,0)
--(axis cs:63,0)
--(axis cs:64,0)
--(axis cs:65,0)
--(axis cs:66,0)
--(axis cs:67,0)
--(axis cs:68,0)
--(axis cs:69,0)
--(axis cs:70,0)
--(axis cs:71,0)
--(axis cs:72,0)
--(axis cs:73,0)
--(axis cs:74,0)
--(axis cs:75,0)
--(axis cs:76,0)
--(axis cs:77,0)
--(axis cs:78,0)
--(axis cs:79,0)
--(axis cs:80,0)
--(axis cs:81,0)
--(axis cs:82,0)
--(axis cs:83,0)
--(axis cs:84,0)
--(axis cs:85,0)
--(axis cs:86,0)
--(axis cs:87,0)
--(axis cs:88,0)
--(axis cs:89,0)
--(axis cs:90,0)
--(axis cs:91,0)
--(axis cs:92,0)
--(axis cs:93,0)
--(axis cs:94,0)
--(axis cs:95,0)
--(axis cs:96,0)
--(axis cs:97,0)
--(axis cs:98,0)
--(axis cs:99,0)
--(axis cs:100,0)
--(axis cs:100,0)
--(axis cs:100,0)
--(axis cs:99,0)
--(axis cs:98,0)
--(axis cs:97,0)
--(axis cs:96,0)
--(axis cs:95,0)
--(axis cs:94,0)
--(axis cs:93,0)
--(axis cs:92,0)
--(axis cs:91,0)
--(axis cs:90,0)
--(axis cs:89,0)
--(axis cs:88,0)
--(axis cs:87,0)
--(axis cs:86,0)
--(axis cs:85,0)
--(axis cs:84,0)
--(axis cs:83,0)
--(axis cs:82,0)
--(axis cs:81,0)
--(axis cs:80,0)
--(axis cs:79,0)
--(axis cs:78,0)
--(axis cs:77,0)
--(axis cs:76,0)
--(axis cs:75,0)
--(axis cs:74,0.169109357384442)
--(axis cs:73,0.169109357384442)
--(axis cs:72,0.338218714768884)
--(axis cs:71,0.338218714768884)
--(axis cs:70,0.507328072153326)
--(axis cs:69,0.507328072153326)
--(axis cs:68,0.676437429537768)
--(axis cs:67,0.676437429537768)
--(axis cs:66,0.991094502297692)
--(axis cs:65,0.991094502297692)
--(axis cs:64,1.30001625812906)
--(axis cs:63,1.30001625812906)
--(axis cs:62,1.62244282266406)
--(axis cs:61,1.62244282266406)
--(axis cs:60,1.99123691052644)
--cycle;
\addlegendimage{area legend, draw=color3, fill=color3, opacity=0.25}
\addlegendentry{Trace replay (95\% conf.)}

\addplot [semithick, color3, dashed, mark=x, mark size=3, mark repeat=5, mark options={solid}]
table {%
60 0.909090909090909
61 0.695187165775401
62 0.695187165775401
63 0.53475935828877
64 0.53475935828877
65 0.374331550802139
66 0.374331550802139
67 0.213903743315508
68 0.213903743315508
69 0.160427807486631
70 0.160427807486631
71 0.106951871657754
72 0.106951871657754
73 0.053475935828877
74 0.053475935828877
75 0
76 0
77 0
78 0
79 0
80 0
81 0
82 0
83 0
84 0
85 0
86 0
87 0
88 0
89 0
90 0
91 0
92 0
93 0
94 0
95 0
96 0
97 0
98 0
99 0
100 0
};
\addlegendentry{Trace replay}
\addplot [semithick, color1, mark=square*, mark size=3, mark repeat=5, mark options={solid}]
table {%
60 0.746822583685925
61 0.608432140148919
62 0.608432140148197
63 0.493927727674002
64 0.493927727673827
65 0.399577433258941
66 0.3995774332589
67 0.322146815785744
68 0.322146815785734
69 0.25885135918801
70 0.258851359188007
71 0.207309141965244
72 0.207309141965243
73 0.165494987648556
74 0.165494987648557
75 0.131697011705569
76 0.131697011705569
77 0.10447618278967
78 0.10447618278967
79 0.082629269282323
80 0.0826292692823229
81 0.0651553440309332
82 0.0651553440309333
83 0.0512258659879562
84 0.0512258659879562
85 0.040158242254872
86 0.0401582422548721
87 0.0313926920053093
88 0.0313926920053093
89 0.024472179478807
90 0.0244721794788071
91 0.0190251513025853
92 0.0190251513025853
93 0.0147507990217112
94 0.0147507990217112
95 0.0114065666536562
96 0.0114065666536562
97 0.0087976317121851
98 0.00879763171218509
99 0.0067681034549972
100 0.00676810345499719
};
\addlegendentry{Batch PU only}
\addplot [semithick, color2, mark=diamond*, mark size=3, mark repeat=5, mark options={solid}]
table {%
60 0.779651093618065
61 0.636041169631591
62 0.636041168699183
63 0.517037219685903
64 0.517037219325188
65 0.418831716587981
66 0.418831716450147
67 0.33811729038256
68 0.338117290330522
69 0.27204045841681
70 0.272040458397393
71 0.218155159439994
72 0.218155159432832
73 0.174377423700836
74 0.174377423698224
75 0.138942158084676
76 0.138942158083734
77 0.110362723831432
78 0.110362723831096
79 0.0873937313593986
80 0.0873937313592796
81 0.068997271875045
82 0.0689972718750035
83 0.0543126440223304
84 0.054312644022316
85 0.0426295116064754
86 0.0426295116064704
87 0.0333643397844683
88 0.0333643397844667
89 0.026039896900334
90 0.0260398969003334
91 0.0202675720334459
92 0.0202675720334457
93 0.0157322395718397
94 0.0157322395718396
95 0.0121793974529468
96 0.0121793974529467
97 0.00940431146122223
98 0.00940431146122223
99 0.00724291104431436
100 0.00724291104431436
};
\addlegendentry{Batch PU and DO}
\addplot [semithick, color4, mark=*, mark size=3, mark repeat=5, mark options={solid}]
table {%
60 0.00836448220234863
61 0.00460115198233185
62 0.00460115198233088
63 0.00247847247318657
64 0.00247847247318636
65 0.00130763388849095
66 0.0013076338884909
67 0.000675882828954354
68 0.000675882828954344
69 0.000342327398628304
70 0.000342327398628302
71 0.00016994216299028
72 0.000169942162990279
73 8.2709583744948e-05
74 8.2709583744948e-05
75 3.9474158879505e-05
76 3.9474158879505e-05
77 1.84790699494596e-05
78 1.84790699494596e-05
79 8.48722239606973e-06
80 8.48722239606972e-06
81 3.8254037035963e-06
82 3.82540370359629e-06
83 1.69247689408478e-06
84 1.69247689408478e-06
85 7.35205772442495e-07
86 7.35205772442494e-07
87 3.13647464203959e-07
88 3.13647464203956e-07
89 1.3143963314763e-07
90 1.31439633147629e-07
91 5.4121067171151e-08
92 5.41210671711504e-08
93 2.19010162481234e-08
94 2.19010162481231e-08
95 8.71206508693567e-09
96 8.71206508693552e-09
97 3.40750427117225e-09
98 3.40750427117213e-09
99 1.31071456163839e-09
100 1.31071456163833e-09
};
\addlegendentry{$M/M/1/K$}
\addplot [semithick, color4, dashed, mark=o, mark size=3, mark repeat=5, mark options={solid,fill opacity=0}]
table {%
60 0.00742203396227009
61 0.00408411237889383
62 0.00408411237889335
63 0.00220090208376336
64 0.00220090208376325
65 0.00116177514796113
66 0.0011617751479611
67 0.0006008364620826
68 0.000600836462082595
69 0.000304509882439552
70 0.000304509882439551
71 0.000151271894999673
72 0.000151271894999673
73 7.36766264710674e-05
74 7.36766264710674e-05
75 3.51900730052377e-05
76 3.51900730052377e-05
77 1.64867390583956e-05
78 1.64867390583956e-05
79 7.57842750406111e-06
80 7.57842750406111e-06
81 3.41868102678287e-06
82 3.41868102678287e-06
83 1.513832232533e-06
84 1.513832232533e-06
85 6.5817164174455e-07
86 6.5817164174455e-07
87 2.810226296053e-07
88 2.810226296053e-07
89 1.17862024843652e-07
90 1.17862024843652e-07
91 4.85632509646476e-08
92 4.85632509646476e-08
93 1.96594307020012e-08
94 1.96594307020012e-08
95 7.81796963325483e-09
96 7.81796963325483e-09
97 3.05198699644267e-09
98 3.05198699644267e-09
99 1.16741160676255e-09
100 1.16741160676255e-09
};
\addlegendentry{Skellam}
\end{axis}

\end{tikzpicture}}
      \subfloat[Time slot: 5-6 PM.
      \label{subfig:station_vs_n_17}]
      {
\begin{tikzpicture}

\definecolor{darkgray176}{RGB}{176,176,176}
\definecolor{lightgray204}{RGB}{204,204,204}

\begin{axis}[
grid style={opacity=0.6},
height=\fheight,
legend cell align={left},
legend style={font=\footnotesize, fill opacity=0.8, draw opacity=1, text opacity=1, draw=lightgray204},
tick align=outside,
tick pos=left,
width=\fwidth,
x grid style={darkgray176},
xlabel={Number of parking spaces (\(\displaystyle K\))},
xmajorgrids,
xmin=60, xmax=100,
xtick style={color=black},
y grid style={darkgray176},
ylabel={Percentage of failed users (\%)},
ymajorgrids,
ymin=0, ymax=2.38015136820862,
ytick style={color=black}
]
\path [draw=color3, fill=color3, opacity=0.25]
(axis cs:60,1.02240291622331)
--(axis cs:60,0.024503648016447)
--(axis cs:61,0.024503648016447)
--(axis cs:62,0)
--(axis cs:63,0)
--(axis cs:64,0)
--(axis cs:65,0)
--(axis cs:66,0)
--(axis cs:67,0)
--(axis cs:68,0)
--(axis cs:69,0)
--(axis cs:70,0)
--(axis cs:71,0)
--(axis cs:72,0)
--(axis cs:73,0)
--(axis cs:74,0)
--(axis cs:75,0)
--(axis cs:76,0)
--(axis cs:77,0)
--(axis cs:78,0)
--(axis cs:79,0)
--(axis cs:80,0)
--(axis cs:81,0)
--(axis cs:82,0)
--(axis cs:83,0)
--(axis cs:84,0)
--(axis cs:85,0)
--(axis cs:86,0)
--(axis cs:87,0)
--(axis cs:88,0)
--(axis cs:89,0)
--(axis cs:90,0)
--(axis cs:91,0)
--(axis cs:92,0)
--(axis cs:93,0)
--(axis cs:94,0)
--(axis cs:95,0)
--(axis cs:96,0)
--(axis cs:97,0)
--(axis cs:98,0)
--(axis cs:99,0)
--(axis cs:100,0)
--(axis cs:100,0)
--(axis cs:100,0)
--(axis cs:99,0)
--(axis cs:98,0)
--(axis cs:97,0)
--(axis cs:96,0)
--(axis cs:95,0)
--(axis cs:94,0)
--(axis cs:93,0)
--(axis cs:92,0)
--(axis cs:91,0)
--(axis cs:90,0)
--(axis cs:89,0)
--(axis cs:88,0)
--(axis cs:87,0)
--(axis cs:86,0)
--(axis cs:85,0)
--(axis cs:84,0)
--(axis cs:83,0)
--(axis cs:82,0)
--(axis cs:81,0)
--(axis cs:80,0)
--(axis cs:79,0)
--(axis cs:78,0)
--(axis cs:77,0.0774393391843056)
--(axis cs:76,0.0774393391843056)
--(axis cs:75,0.154878678368611)
--(axis cs:74,0.154878678368611)
--(axis cs:73,0.232318017552917)
--(axis cs:72,0.232318017552917)
--(axis cs:71,0.356329301428339)
--(axis cs:70,0.356329301428339)
--(axis cs:69,0.481605115630168)
--(axis cs:68,0.481605115630168)
--(axis cs:67,0.602262248492086)
--(axis cs:66,0.602262248492086)
--(axis cs:65,0.726274006145137)
--(axis cs:64,0.726274006145137)
--(axis cs:63,0.849935258964143)
--(axis cs:62,0.849935258964143)
--(axis cs:61,1.02240291622331)
--(axis cs:60,1.02240291622331)
--cycle;
\addlegendimage{area legend, draw=color3, fill=color3, opacity=0.25}
\addlegendentry{Trace replay (95\% conf.)}

\addplot [semithick, color3, dashed, mark=x, mark size=3, mark repeat=5, mark options={solid}]
table {%
60 0.420064245119842
61 0.420064245119842
62 0.321225599209291
63 0.321225599209291
64 0.271806276254015
65 0.271806276254015
66 0.22238695329874
67 0.22238695329874
68 0.172967630343464
69 0.172967630343464
70 0.123548307388189
71 0.123548307388189
72 0.0741289844329133
73 0.0741289844329133
74 0.0494193229552755
75 0.0494193229552755
76 0.0247096614776378
77 0.0247096614776378
78 0
79 0
80 0
81 0
82 0
83 0
84 0
85 0
86 0
87 0
88 0
89 0
90 0
91 0
92 0
93 0
94 0
95 0
96 0
97 0
98 0
99 0
100 0
};
\addlegendentry{Trace replay}
\addplot [semithick, color1, mark=square*, mark size=3, mark repeat=5, mark options={solid}]
table {%
60 0.468433093320427
61 0.468252641433928
62 0.363350581909837
63 0.363221041450169
64 0.279047697507984
65 0.278954982215731
66 0.212148141382096
67 0.21208197942753
68 0.159641755334678
69 0.159594680819066
70 0.118889316034626
71 0.118855920073877
72 0.0876143229494169
73 0.0875906995226407
74 0.0638843431497133
75 0.0638676805276094
76 0.0460846244360598
77 0.0460729050148122
78 0.0328866237184079
79 0.0328784042743963
80 0.0232138648350047
81 0.0232081162172676
82 0.016207190350648
83 0.0162031809401477
84 0.0111910570237279
85 0.0111882683017777
86 0.00764209133990112
87 0.00764015692746621
88 0.00516070791508379
89 0.00515936970677145
90 0.0034462272509846
91 0.0034453039553037
92 0.00227562699404765
93 0.00227499164560709
94 0.00148582932947471
95 0.00148539326686072
96 0.000959265220071288
97 0.000958966707195178
98 0.000612356877703172
99 0.000612153048607706
100 0.000386512644940587
};
\addlegendentry{Batch PU only}
\addplot [semithick, color2, mark=diamond*, mark size=3, mark repeat=5, mark options={solid}]
table {%
60 1.88981064052463
61 1.88863632226
62 1.650932535543
63 1.65004826209008
64 1.4381076429644
65 1.43744418268623
66 1.24912698515964
67 1.24863098428869
68 1.08187737627994
69 1.08150788731638
70 0.934350417451085
71 0.934076143239866
72 0.804649399552362
73 0.804446516201151
74 0.690994135645167
75 0.690844581085478
76 0.591723811838664
77 0.591613946940698
78 0.505297996608104
79 0.505217562762455
80 0.430295985514479
81 0.430237296873018
82 0.365414682375204
83 0.365372002849521
84 0.309465230827893
85 0.3094342957993
86 0.261368613624743
87 0.261346264419632
88 0.220150432614139
89 0.220134338408465
90 0.184935071873403
91 0.184923519047129
92 0.154939431408422
93 0.154931164683193
94 0.129466400642449
95 0.129460503784763
96 0.107898220817582
97 0.107894027430473
98 0.0896898644846749
99 0.089686891575427
100 0.0743625393311408
};
\addlegendentry{Batch PU and DO}
\addplot [semithick, color4, mark=*, mark size=3, mark repeat=5, mark options={solid}]
table {%
60 0.191535568763587
61 0.191535527765376
62 0.140300724173346
63 0.14030070448845
64 0.101610216711518
65 0.101610207377092
66 0.0727546327660006
67 0.072754628394536
68 0.0515006581359335
69 0.0515006561140628
70 0.0360396627863128
71 0.0360396618627375
72 0.0249318828029718
73 0.0249318823863019
74 0.0170502139658007
75 0.017050213780138
76 0.0115266231346952
77 0.0115266230529837
78 0.0077032120475398
79 0.00770321201201887
80 0.0050891092189189
81 0.00508910920366621
82 0.00332366291205968
83 0.00332366290558995
84 0.00214587706393809
85 0.0021458770612271
86 0.0013696665296862
87 0.00136966652856394
88 0.000864287779782394
89 0.000864287779323398
90 0.000539198368444685
91 0.000539198368259202
92 0.000332583108157424
93 0.000332583108083362
94 0.000202828722606731
95 0.000202828722577508
96 0.000122307741920698
97 0.000122307741909305
98 7.29276921367069e-05
99 7.29276921323162e-05
100 4.29996524537335e-05
};
\addlegendentry{$M/M/1/K$}
\addplot [semithick, color4, dashed, mark=o, mark size=3, mark repeat=5, mark options={solid,fill opacity=0}]
table {%
60 0.154203863772073
61 0.154203847746789
62 0.112796839780702
63 0.112796831917123
64 0.0815893746889155
65 0.081589370882078
66 0.0583554040808039
67 0.0583554022624878
68 0.0412685652845722
69 0.0412685644275985
70 0.028855753502964
71 0.028855753104406
72 0.0199483898266143
73 0.0199483896436884
74 0.0136344209811595
75 0.0136344208982981
76 0.00921325764147288
77 0.00921325760442552
78 0.00615509274396812
79 0.00615509272761783
80 0.00406537687601645
81 0.00406537686889297
82 0.00265469333804525
83 0.00265469333498122
84 0.00171387883482058
85 0.00171387883351931
86 0.00109396930207846
87 0.00109396930153277
88 0.000690396357542469
89 0.00069039635731649
90 0.000430795456384014
91 0.000430795456291593
92 0.000265788168700149
93 0.000265788168662816
94 0.000162146021506166
95 0.00016214602149127
96 9.78134835817161e-05
97 9.78134835758448e-05
98 5.83485284534819e-05
99 5.83485284511956e-05
100 3.44205668929924e-05
};
\addlegendentry{Skellam}
\end{axis}

\end{tikzpicture}}
  \caption{Effect of number of parking spaces $K$ on user failure, starting with $n_0=\lceil K/2\rceil$ bikes.}
  \label{fig:failure_spaces}\vspace{-0.45cm}
\end{figure*}

\begin{figure*}[t]
    \centering
    \subfloat[Time slot: 8-9 AM.\label{subfig:failure over init bike_8-9}]
    {\input{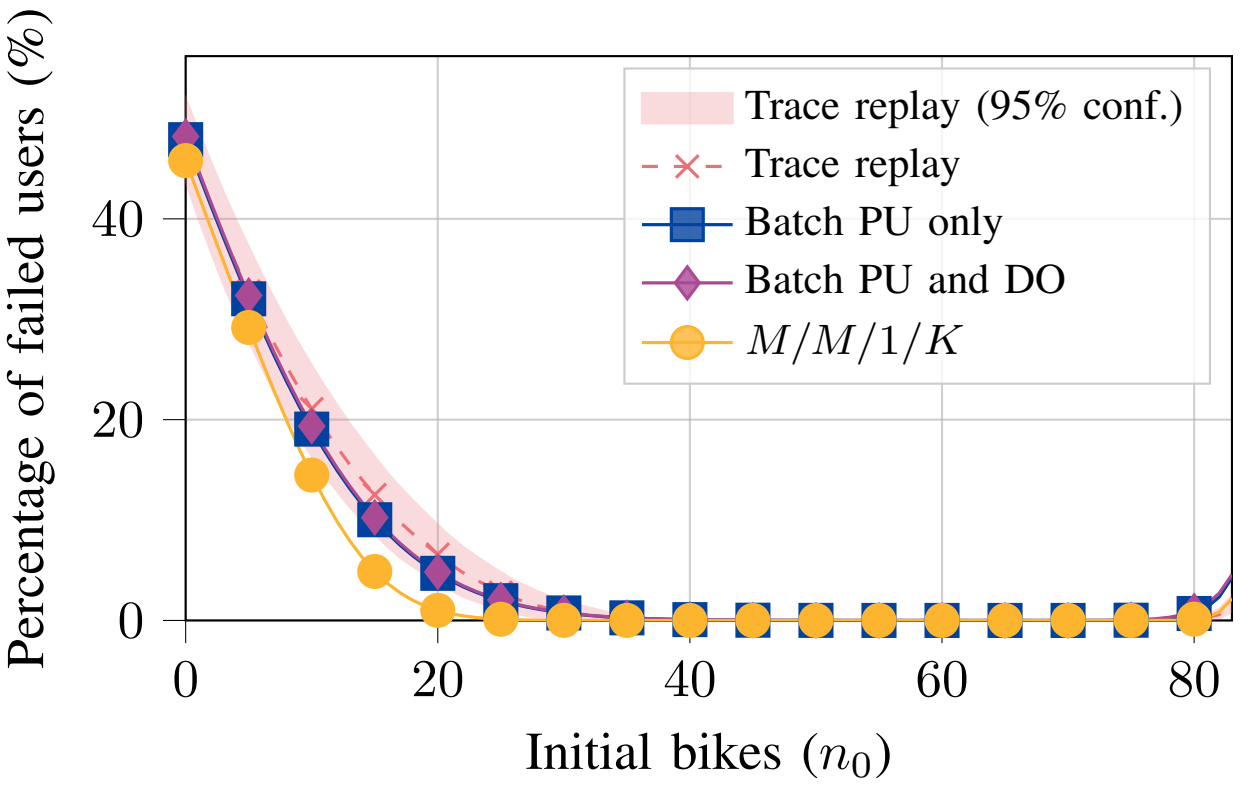}}
    \subfloat[Time slot: 5-6 PM.\label{subfig:failure over init bike_17-18}]
    {\input{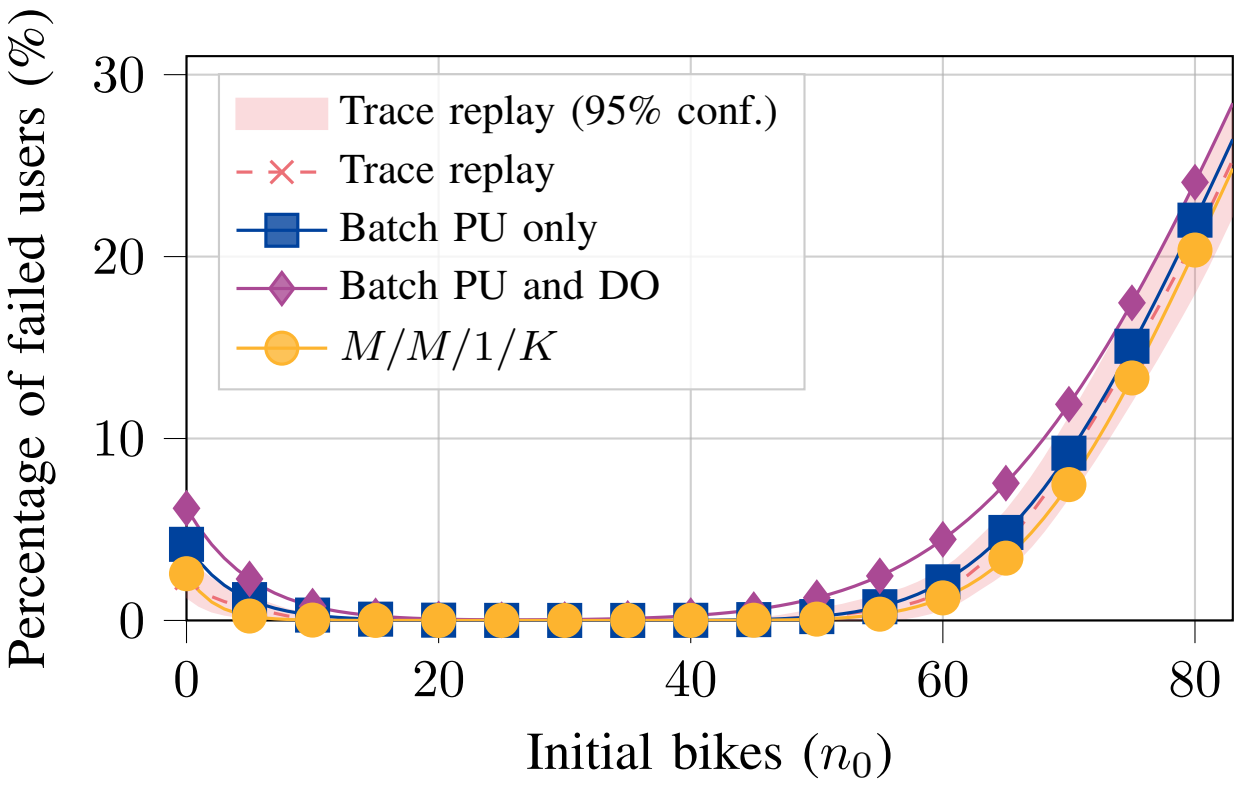}}
    \caption{Effect of initial bike number on user failure with $K=83$.}
    \label{fig:failure over init bike}
\end{figure*}

We then consider the accuracy of the models with respect to user failures, the critical metric for rebalancing. Fig.~\ref{fig:failure_spaces} shows the effect of varying the number of stalls on the expected failure percentage using different simulation frameworks. 
We compared the results of a simulation replaying the traces from the dataset as a proxy for the real demand with the analytical performance, obtained by running a \gls{dtmc} corresponding to the parameters of each model with a time step of 10~s for an hour.
We compare two versions of the batch model: one with batches for pick-ups only (Batch \gls{pu} only), and one with batches for both pick-ups and drop-offs (Batch \gls{pu} and \gls{do}). The $M/M/1/K$ model uses individual events in both directions. The batch event rates are chosen so that the effective user rates $\mu\mathbb{E}[b_{\mathrm{PU}}]$ and $\lambda\mathbb{E}[b_{\mathrm{DO}}]$ match the corresponding hourly counts in Table~\ref{tab:parameters}. The Skellam approximation uses the net demand over the full hour and yields failure percentages close to those of $M/M/1/K$ in these capacity sweeps.
In the 8-9 AM slot, pick-ups are in Category 2 and drop-offs are in Category 1. While failures are relatively rare, as Fig.~\ref{subfig:station_vs_n_8} shows, the $M/M/1/K$ model predicts a very small number of failures even if the station is underdimensioned, while the batch models follow the replay estimates more closely. 
For example, at $K=60$, the $M/M/1/K$ model predicts a failure rate close to zero. The batch models predict $0.75\%$ when batching only pick-ups and $0.78\%$ when batching both pick-ups and drop-offs. Replaying the real demand trace yields a failure rate of $0.91\%$.
The same trend can be observed in Fig.~\ref{subfig:station_vs_n_17}, which shows the results for the 5-6 PM interval. 
In this case, both directions are in Category 2.
Across the capacity sweep, the pick-up-only batch model closely matches the failure rates measured using the real demand trace, while batching both directions predicts higher rates.
At $K=60$, the failure rate measured using the real demand trace is $0.42\%$. The batch models predict $0.47\%$ for batch \gls{pu} and $1.89\%$ for batch \gls{pu} and \gls{do}.

In terms of rebalancing optimization, it is even more important to consider the effect of the number of bikes available at the beginning of a given period on the subsequent failure rate. 
This effect is shown in Fig.~\ref{fig:failure over init bike}, considering the real maximum capacity $K=83$. 
In the 8-9 AM interval, the demand imbalance makes the risk of the station emptying out more significant, as shown in Fig.~\ref{subfig:failure over init bike_8-9}: having fewer available bikes leads to a significant unsatisfied demand. 
If we consider the station to have $n_0=10$ bikes at the beginning of the period, we observe a 21.07\% failure rate in the real demand trace replay, compared with $19.06\%$ for pick-up-only batching, $19.36\%$ for batching both directions, and $14.48\%$ for $M/M/1/K$.
Both batch models overestimate failures near full initial inventory, where a specific order of pick-ups and drop-offs can strongly affect the outcome. 
In the 5-6 PM interval, the demand imbalance is reversed and the main risk is that the station becomes full, as shown in Fig.~\ref{subfig:failure over init bike_17-18}. 
Starting the period with $n_0=70$ bikes, the failure rate measured using the real demand trace is $8.90\%$. The predicted rates are $9.19\%$ for pick-up-only batching, $11.88\%$ for batching both directions, and $7.47\%$ for the $M/M/1/K$ model.
When the station is nearly full, failures also depend on when return batches arrive relative to pick-ups that free stalls. Collapsing each return batch to its first return could therefore increase the failure rate. This sensitivity to return timing may help explain why batching both directions overestimates failures in the evening.

\subsection{Upper West Side station}
\label{subsec:upper_west_side}

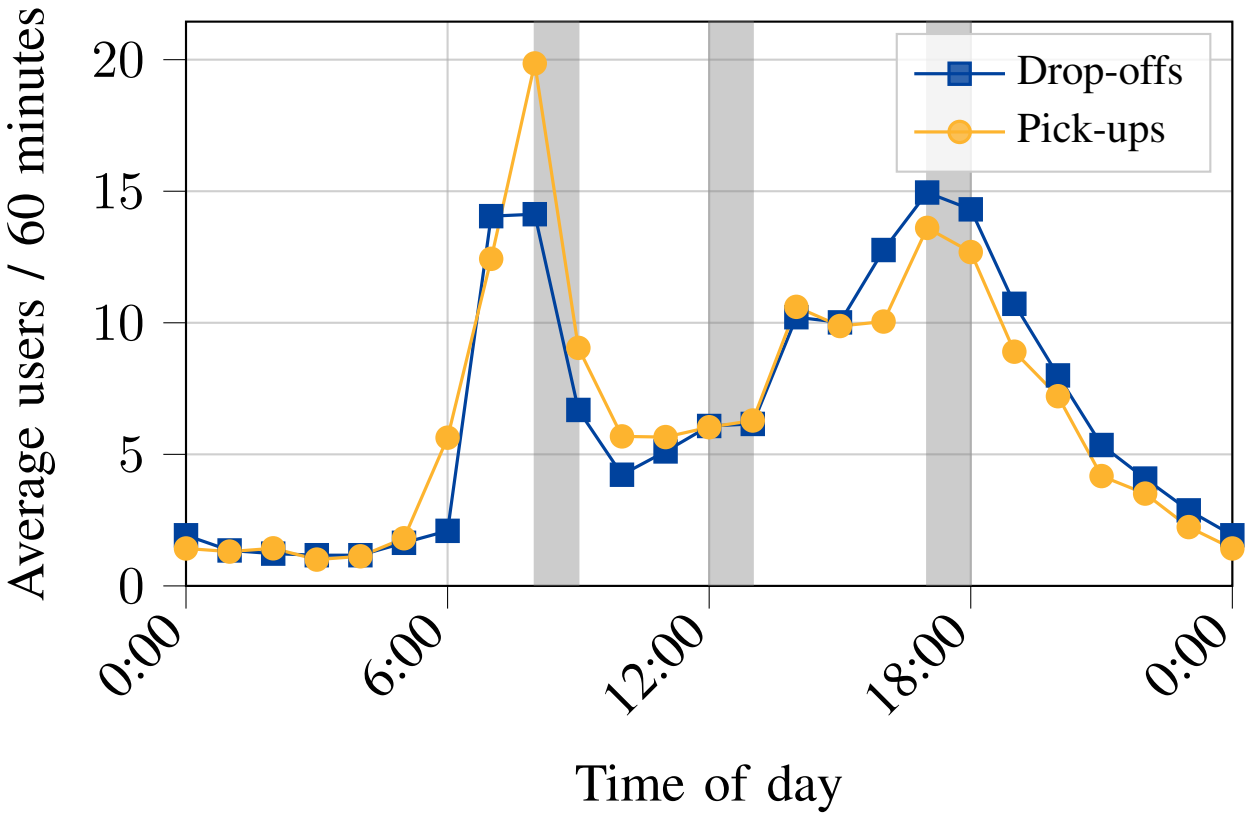
\begin{figure}[t]
    \centering
\begin{tikzpicture}

\definecolor{darkgray176}{RGB}{176,176,176}
\definecolor{gray}{RGB}{128,128,128}
\definecolor{lightgray204}{RGB}{204,204,204}

\begin{axis}[
grid style={opacity=0.6},
height=\fheight,
legend cell align={left},
legend style={font=\footnotesize, fill opacity=0.8, draw opacity=1, text opacity=1, draw=lightgray204},
tick align=outside,
tick pos=left,
width=\fwidth,
x grid style={darkgray176},
xlabel={Time of day},
xmajorgrids,
xmin=0, xmax=1440,
xtick style={color=black},
xtick={0,360,720,1080,1440},
xticklabel style={rotate=45.0,anchor=east},
xticklabels={0:00,6:00,12:00,18:00,0:00},
y grid style={darkgray176},
ylabel={Average users / 60 minutes},
ymajorgrids,
ymin=0, ymax=21.4457142857143,
ytick style={color=black}
]
\path [draw=gray, fill=gray, opacity=0.4]
(axis cs:480,21.4457142857143)
--(axis cs:480,0)
--(axis cs:540,0)
--(axis cs:540,21.4457142857143)
--(axis cs:540,21.4457142857143)
--(axis cs:480,21.4457142857143)
--cycle;

\path [draw=gray, fill=gray, opacity=0.4]
(axis cs:720,21.4457142857143)
--(axis cs:720,0)
--(axis cs:780,0)
--(axis cs:780,21.4457142857143)
--(axis cs:780,21.4457142857143)
--(axis cs:720,21.4457142857143)
--cycle;

\path [draw=gray, fill=gray, opacity=0.4]
(axis cs:1020,21.4457142857143)
--(axis cs:1020,0)
--(axis cs:1080,0)
--(axis cs:1080,21.4457142857143)
--(axis cs:1080,21.4457142857143)
--(axis cs:1020,21.4457142857143)
--cycle;

\addplot [semithick, color1, mark=square*, mark size=2, mark options={solid}]
table {%
0 1.92452830188679
60 1.34782608695652
120 1.22727272727273
180 1.16666666666667
240 1.16666666666667
300 1.63829787234043
360 2.09302325581395
420 14.0526315789474
480 14.1269841269841
540 6.6875
600 4.2258064516129
660 5.11111111111111
720 6.078125
780 6.15625
840 10.2121212121212
900 10.0153846153846
960 12.765625
1020 14.9508196721311
1080 14.3114754098361
1140 10.7213114754098
1200 8
1260 5.35483870967742
1320 4.07936507936508
1380 2.87037037037037
1440 1.92452830188679
};
\addlegendentry{Drop-offs}
\addplot [semithick, color4, mark=*, mark size=2, mark options={solid}]
table {%
0 1.42307692307692
60 1.30434782608696
120 1.42857142857143
180 1
240 1.125
300 1.81132075471698
360 5.63333333333333
420 12.4310344827586
480 19.8571428571429
540 9.046875
600 5.68253968253968
660 5.65625
720 6.03125
780 6.28571428571429
840 10.6060606060606
900 9.87692307692308
960 10.046875
1020 13.6065573770492
1080 12.6885245901639
1140 8.90163934426229
1200 7.20967741935484
1260 4.17460317460317
1320 3.50877192982456
1380 2.23529411764706
1440 1.42307692307692
};
\addlegendentry{Pick-ups}
\end{axis}

\end{tikzpicture}
    \caption{Upper West Side station demand pattern.}
    \label{fig:arr_dep_pareto}
\end{figure}

We then consider a station in the Upper West Side area, on the corner between West 89th Street and Columbus Avenue. The station has $K=39$ bike stalls and it is located close to Central Park, exhibiting Category 4 pick-ups and Category 2 drop-offs between 8 and 9 AM. We compare the $M/\text{Par}/1/K$ model with the batch model for both directions and the $M/M/1/K$ model, together with its Skellam approximation. The station parameters are summarized in Table~\ref{tab:parameters_pareto}, and the daily trend is shown in Fig.~\ref{fig:arr_dep_pareto}. As this station is much smaller, correctly modeling the pick-up process is particularly critical in the 8-9 AM period, which has a strongly unbalanced demand.

\begin{table}[t]
\centering
\caption{W 89th St. \& Columbus Ave. station parameters.}\label{tab:parameters_pareto}
\small
\setlength{\tabcolsep}{3pt}
\resizebox{\columnwidth}{!}{\begin{tabular}{lcccccccc}
\toprule
 & \multicolumn{2}{c}{Events/h} & \multicolumn{2}{c}{Inter-batch time (min)} & \multicolumn{2}{c}{Users per batch} & \multicolumn{2}{c}{Category}\\
\cmidrule(lr){2-3}\cmidrule(lr){4-5}\cmidrule(lr){6-7}\cmidrule(lr){8-9}
Time slot & PU & DO & PU & DO & PU & DO & PU & DO \\
\midrule
8--9 AM & 19.86 & 14.13 & 8.67 & 11.59 & 1.59 & 1.38 & 4 & 2\\
12--1 PM & 6.03 & 6.08 & 17.08 & 20.30 & 1.15 & 1.18 & 1 & 1\\
5--6 PM & 13.61 & 14.95 & 13.39 & 12.37 & 1.34 & 1.33 & 1 & 1\\
\bottomrule
\end{tabular}}\vspace{-0.2cm}
\end{table}

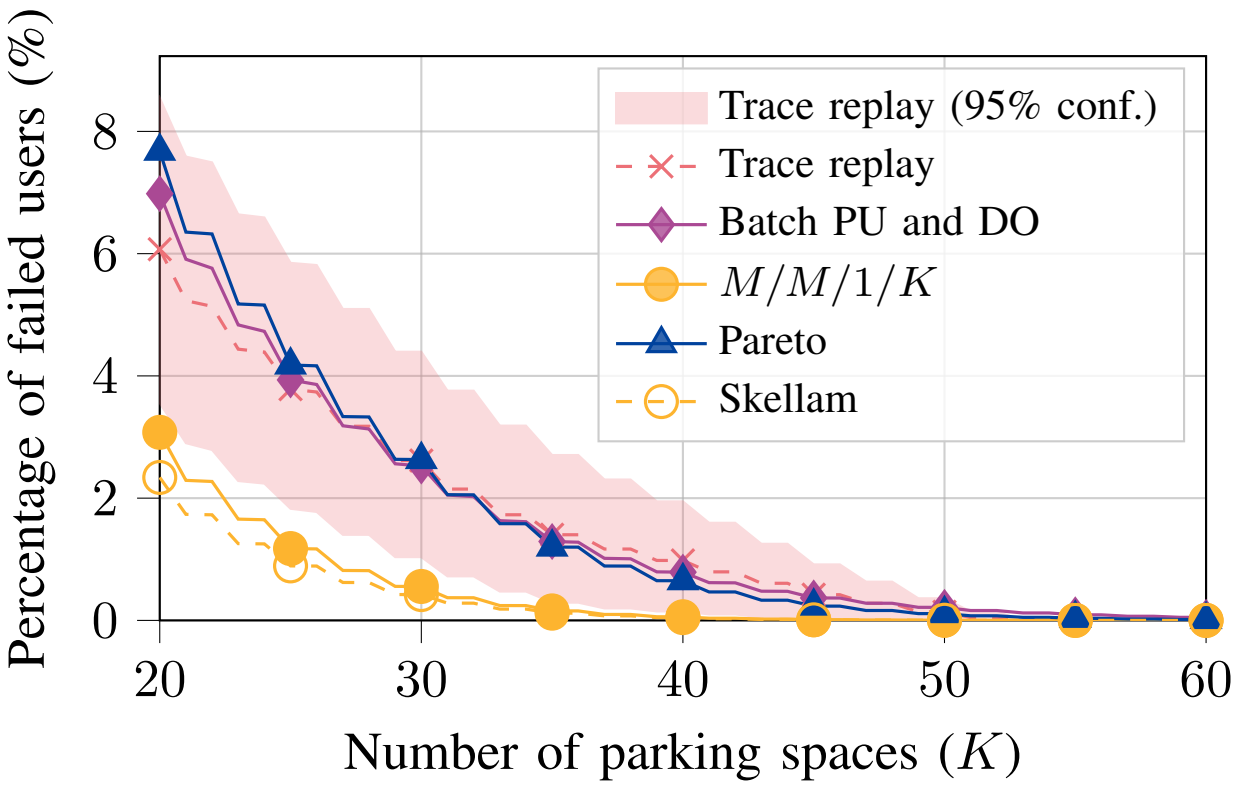
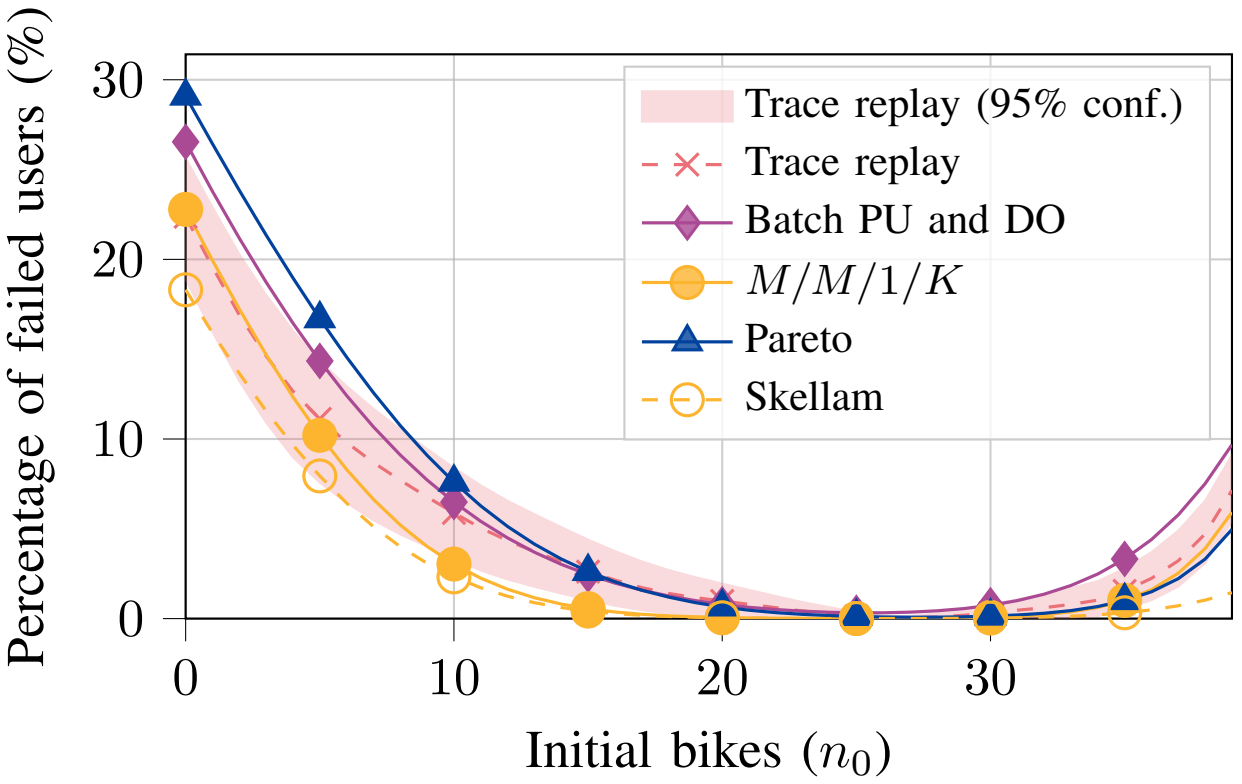
\begin{figure}[t]
    \centering
    \subfloat[Effect of the total number of stalls $K$.\label{subfig:n_pareto}]
      {
\begin{tikzpicture}

\definecolor{darkgray176}{RGB}{176,176,176}
\definecolor{lightgray204}{RGB}{204,204,204}

\begin{axis}[
grid style={opacity=0.6},
height=\fheight,
legend cell align={left},
legend style={font=\footnotesize, fill opacity=0.8, draw opacity=1, text opacity=1, draw=lightgray204},
tick align=outside,
tick pos=left,
width=\fwidth,
x grid style={darkgray176},
xlabel={Number of parking spaces (\(\displaystyle K\))},
xmajorgrids,
xmin=20, xmax=60,
xtick style={color=black},
y grid style={darkgray176},
ylabel={Percentage of failed users (\%)},
ymajorgrids,
ymin=0, ymax=9.23168997519502,
ytick style={color=black}
]
\path [draw=color3, fill=color3, opacity=0.25]
(axis cs:20,8.54786108814353)
--(axis cs:20,3.55254859787071)
--(axis cs:21,2.89993444826698)
--(axis cs:22,2.78882859980988)
--(axis cs:23,2.28034158878469)
--(axis cs:24,2.23863397713036)
--(axis cs:25,1.82647838375096)
--(axis cs:26,1.77446361494875)
--(axis cs:27,1.40040223113756)
--(axis cs:28,1.40040223113756)
--(axis cs:29,1.0354586925588)
--(axis cs:30,1.0354586925588)
--(axis cs:31,0.720906282183316)
--(axis cs:32,0.720906282183316)
--(axis cs:33,0.472437564024978)
--(axis cs:34,0.472437564024978)
--(axis cs:35,0.290409241640936)
--(axis cs:36,0.290409241640936)
--(axis cs:37,0.196560196560197)
--(axis cs:38,0.196560196560197)
--(axis cs:39,0.147420147420147)
--(axis cs:40,0.147420147420147)
--(axis cs:41,0.0982800982800983)
--(axis cs:42,0.0982800982800983)
--(axis cs:43,0.0491400491400491)
--(axis cs:44,0.0491400491400491)
--(axis cs:45,0)
--(axis cs:46,0)
--(axis cs:47,0)
--(axis cs:48,0)
--(axis cs:49,0)
--(axis cs:50,0)
--(axis cs:51,0)
--(axis cs:52,0)
--(axis cs:53,0)
--(axis cs:54,0)
--(axis cs:55,0)
--(axis cs:56,0)
--(axis cs:57,0)
--(axis cs:58,0)
--(axis cs:59,0)
--(axis cs:60,0)
--(axis cs:60,0)
--(axis cs:60,0)
--(axis cs:59,0)
--(axis cs:58,0)
--(axis cs:57,0)
--(axis cs:56,0)
--(axis cs:55,0)
--(axis cs:54,0)
--(axis cs:53,0)
--(axis cs:52,0.144301880346154)
--(axis cs:51,0.144301880346154)
--(axis cs:50,0.361672745312266)
--(axis cs:49,0.361672745312266)
--(axis cs:48,0.633722171708822)
--(axis cs:47,0.633722171708822)
--(axis cs:46,0.915903413821815)
--(axis cs:45,0.915903413821815)
--(axis cs:44,1.25301506778996)
--(axis cs:43,1.25301506778996)
--(axis cs:42,1.59690632234864)
--(axis cs:41,1.59690632234864)
--(axis cs:40,1.94700287285209)
--(axis cs:39,1.94700287285209)
--(axis cs:38,2.30456827974378)
--(axis cs:37,2.30456827974378)
--(axis cs:36,2.70520225834996)
--(axis cs:35,2.70520225834996)
--(axis cs:34,3.18645929131285)
--(axis cs:33,3.18645929131285)
--(axis cs:32,3.75822395073732)
--(axis cs:31,3.75822395073732)
--(axis cs:30,4.39525666990315)
--(axis cs:29,4.39525666990315)
--(axis cs:28,5.09410979550602)
--(axis cs:27,5.09410979550602)
--(axis cs:26,5.81346163547394)
--(axis cs:25,5.84900409963155)
--(axis cs:24,6.59159705828243)
--(axis cs:23,6.64241915365146)
--(axis cs:22,7.4930808255986)
--(axis cs:21,7.58776327137378)
--(axis cs:20,8.54786108814353)
--cycle;
\addlegendimage{area legend, draw=color3, fill=color3, opacity=0.25}
\addlegendentry{Trace replay (95\% conf.)}

\addplot [semithick, color3, dashed, mark=x, mark size=3, mark repeat=5, mark options={solid}]
table {%
20 6.07192900513779
21 5.23120037365717
22 5.13778608127043
23 4.43717888836992
24 4.39047174217655
25 3.78327884166277
26 3.73657169546941
27 3.176085941149
28 3.176085941149
29 2.61560018682858
30 2.61560018682858
31 2.14852872489491
32 2.14852872489491
33 1.7281644091546
34 1.7281644091546
35 1.40121438580103
36 1.40121438580103
37 1.16767865483419
38 1.16767865483419
39 0.980850070060719
40 0.980850070060719
41 0.794021485287249
42 0.794021485287249
43 0.607192900513779
44 0.607192900513779
45 0.420364315740308
46 0.420364315740308
47 0.280242877160206
48 0.280242877160206
49 0.140121438580103
50 0.140121438580103
51 0.0467071461933676
52 0.0467071461933676
53 0
54 0
55 0
56 0
57 0
58 0
59 0
60 0
};
\addlegendentry{Trace replay}
\addplot [semithick, color2, mark=diamond*, mark size=3, mark repeat=5, mark options={solid}]
table {%
20 6.98080596649815
21 5.90863137375319
22 5.76145093059954
23 4.83424859580888
24 4.72887866844661
25 3.93399762265056
26 3.85928037382715
27 3.18375948189218
28 3.13133490818585
29 2.56218259952161
30 2.52580067766554
31 2.0503137747282
32 2.02534333150569
33 1.63138867457581
34 1.61443862479787
35 1.29067126399793
36 1.27929070169583
37 1.01530353090819
38 1.00774454578323
39 0.79415497172443
40 0.789187474533404
41 0.617669749556587
42 0.614439333156362
43 0.477712568081894
44 0.475633341964342
45 0.36741613761547
46 0.366091353851301
47 0.281032686555983
48 0.280196953888565
49 0.213792091785945
50 0.213269997879711
51 0.161768733967029
52 0.161445684737475
53 0.121758688547493
54 0.121560669293973
55 0.0911683106236512
56 0.0910480443066492
57 0.0679147369299188
58 0.0678423505352933
59 0.0503383511662309
60 0.0502951670875057
};
\addlegendentry{Batch PU and DO}
\addplot [semithick, color4, mark=*, mark size=3, mark repeat=5, mark options={solid}]
table {%
20 3.0769262771189
21 2.29112541078643
22 2.2725565950617
23 1.65683712482257
24 1.64648625570054
25 1.17511925853448
26 1.1694817864098
27 0.816990839781347
28 0.813991637613807
29 0.556544257537055
30 0.554985857563145
31 0.371354013305637
32 0.370563205135926
33 0.242649204645005
34 0.24225730584847
35 0.155238887483154
36 0.155049217008742
37 0.0972319318840087
38 0.0971422759710887
39 0.0596187759993648
40 0.0595773801041389
41 0.035786696542286
42 0.0357680244254373
43 0.0210300322018727
44 0.0210218030011423
45 0.0120995036958372
46 0.0120959594093597
47 0.00681625757568386
48 0.0068147654887624
49 0.00376033846216664
50 0.00375972435074091
51 0.00203175181955297
52 0.00203150465456266
53 0.00107533714484917
54 0.001075239843962
55 0.000557599596774328
56 0.000557562121609598
57 0.000283323532554316
58 0.000283309407934162
59 0.000141093815990019
60 0.000141088604905443
};
\addlegendentry{$M/M/1/K$}
\addplot [semithick, color1, mark=triangle*, mark size=3, mark repeat=5, mark options={solid}]
table {%
20 7.67554558168277
21 6.35238126212855
22 6.32229702626815
23 5.17692783035743
24 5.15876887718043
25 4.17764334731844
26 4.16490497717935
27 3.33447165577129
28 3.3282379852777
29 2.6352164438807
30 2.63142203575417
31 2.05684023373554
32 2.05440097136848
33 1.58253921791828
34 1.5811840721588
35 1.19930399713793
36 1.19849090968225
37 0.889788705673182
38 0.888975618217495
39 0.6496568770937
40 0.649114818789909
41 0.465628082956603
42 0.465628082956603
43 0.330384536160709
44 0.330384536160709
45 0.233627128933988
46 0.233627128933988
47 0.162075432833556
48 0.162075432833556
49 0.111121952277187
50 0.111121952277187
51 0.0753461042269706
52 0.0753461042269706
53 0.0501403931006819
54 0.0501403931006819
55 0.0336076148350517
56 0.0336076148350517
57 0.022495419607333
58 0.022495419607333
59 0.0143645450504656
60 0.0143645450504656
};
\addlegendentry{Pareto}
\addplot [semithick, color4, dashed, mark=o, mark size=3, mark repeat=5, mark options={solid,fill opacity=0}]
table {%
20 2.33895364840541
21 1.73502533425649
22 1.72760040911248
23 1.25601906779153
24 1.25172147241428
25 0.891644751102498
26 0.889221654778664
27 0.620457933782447
28 0.619126925554571
29 0.423067622955011
30 0.422355227042841
31 0.282596223734201
32 0.282224629055405
33 0.184880732021259
34 0.184691797450728
35 0.118445931077538
36 0.118352273652149
37 0.0743033815615537
38 0.0742581059698242
39 0.0456387279470874
40 0.0456173785422532
41 0.0274466370232231
42 0.0274368145458419
43 0.0161616237057115
44 0.0161572132009488
45 0.00931846136975441
46 0.00931652802379191
47 0.00526140476890988
48 0.00526057718916119
49 0.0029093948254054
50 0.00290904879328926
51 0.00157579982457161
52 0.00157565845425393
53 0.000836100449147361
54 0.000836043998941907
55 0.000434653273383385
56 0.000434631235533485
57 0.000221425738026926
58 0.000221417324064385
59 0.000110558483221804
60 0.000110555340609494
};
\addlegendentry{Skellam}
\end{axis}

\end{tikzpicture}}
      \hfill
      \subfloat[Effect of the initial number of available bikes $n_0$. \label{subfig:init_pareto}]
      {\begin{tikzpicture}

\definecolor{darkgray176}{RGB}{176,176,176}
\definecolor{lightgray204}{RGB}{204,204,204}

\begin{axis}[
grid style={opacity=0.6},
height=\fheight,
legend cell align={left},
legend style={font=\footnotesize, fill opacity=0.8, draw opacity=1, text opacity=1, draw=lightgray204},
tick align=outside,
tick pos=left,
width=\fwidth,
x grid style={darkgray176},
xlabel={Initial bikes (\(\displaystyle n_0\))},
xmajorgrids,
xmin=0, xmax=39,
xtick style={color=black},
y grid style={darkgray176},
ylabel={Percentage of failed users (\%)},
ymajorgrids,
ymin=0, ymax=31.4167235827886,
ytick style={color=black}
]
\path [draw=color3, fill=color3, opacity=0.25]
(axis cs:0,25.6386504538042)
--(axis cs:0,18.8832358414069)
--(axis cs:1,15.9613422852248)
--(axis cs:2,13.2234789169738)
--(axis cs:3,10.9195329328733)
--(axis cs:4,8.97620974899705)
--(axis cs:5,7.57050771953931)
--(axis cs:6,6.44681719129363)
--(axis cs:7,5.47457946406739)
--(axis cs:8,4.69077060178159)
--(axis cs:9,4.0114254116667)
--(axis cs:10,3.31543357097563)
--(axis cs:11,2.67987901148394)
--(axis cs:12,2.18032024461358)
--(axis cs:13,1.77446361494875)
--(axis cs:14,1.40040223113756)
--(axis cs:15,1.0354586925588)
--(axis cs:16,0.720906282183316)
--(axis cs:17,0.472437564024978)
--(axis cs:18,0.290409241640936)
--(axis cs:19,0.196560196560197)
--(axis cs:20,0.147420147420147)
--(axis cs:21,0.0982800982800983)
--(axis cs:22,0.0491400491400491)
--(axis cs:23,0)
--(axis cs:24,0)
--(axis cs:25,0)
--(axis cs:26,0)
--(axis cs:27,0)
--(axis cs:28,0)
--(axis cs:29,0)
--(axis cs:30,0)
--(axis cs:31,0)
--(axis cs:32,0)
--(axis cs:33,0.0471470164385497)
--(axis cs:34,0.141035454105219)
--(axis cs:35,0.524894320612889)
--(axis cs:36,1.0267690565032)
--(axis cs:37,1.78482832183452)
--(axis cs:38,3.08478546480672)
--(axis cs:39,5.41496550964629)
--(axis cs:39,9.1143674989853)
--(axis cs:39,9.1143674989853)
--(axis cs:38,6.56039189792567)
--(axis cs:37,4.89914603651089)
--(axis cs:36,3.69890272164167)
--(axis cs:35,2.79279898029898)
--(axis cs:34,2.08800393846144)
--(axis cs:33,1.69731611917343)
--(axis cs:32,1.35789648265568)
--(axis cs:31,1.06954473893074)
--(axis cs:30,0.784660654757161)
--(axis cs:29,0.508938308147686)
--(axis cs:28,0.293545666410913)
--(axis cs:27,0.146772833205456)
--(axis cs:26,0.144301880346154)
--(axis cs:25,0.361672745312266)
--(axis cs:24,0.633722171708822)
--(axis cs:23,0.915903413821815)
--(axis cs:22,1.25301506778996)
--(axis cs:21,1.59690632234864)
--(axis cs:20,1.94700287285209)
--(axis cs:19,2.30456827974378)
--(axis cs:18,2.70520225834996)
--(axis cs:17,3.18645929131285)
--(axis cs:16,3.75822395073732)
--(axis cs:15,4.39525666990315)
--(axis cs:14,5.09410979550602)
--(axis cs:13,5.81346163547394)
--(axis cs:12,6.5566811285138)
--(axis cs:11,7.41816759672057)
--(axis cs:10,8.39862976108515)
--(axis cs:9,9.44373790740457)
--(axis cs:8,10.5410761404474)
--(axis cs:7,11.6824493212705)
--(axis cs:6,12.9416794285231)
--(axis cs:5,14.3644424255276)
--(axis cs:4,16.0228286112985)
--(axis cs:3,18.0246410574954)
--(axis cs:2,20.2886978061265)
--(axis cs:1,22.9009314994788)
--(axis cs:0,25.6386504538042)
--cycle;
\addlegendimage{area legend, draw=color3, fill=color3, opacity=0.25}
\addlegendentry{Trace replay (95\% conf.)}

\addplot [semithick, color3, dashed, mark=x, mark size=3, mark repeat=5, mark options={solid}]
coordinates {
(0,22.3727230266231)
(1,19.570294255021)
(2,16.9079869219991)
(3,14.6193367585241)
(4,12.6576366184026)
(5,11.1163007940215)
(6,9.80850070060719)
(7,8.68752919196637)
(8,7.70667912190565)
(9,6.7725361980383)
(10,5.88510042036432)
(11,5.0443717888837)
(12,4.34376459598319)
(13,3.73657169546941)
(14,3.176085941149)
(15,2.61560018682858)
(16,2.14852872489491)
(17,1.7281644091546)
(18,1.40121438580103)
(19,1.16767865483419)
(20,0.980850070060719)
(21,0.794021485287249)
(22,0.607192900513779)
(23,0.420364315740308)
(24,0.280242877160206)
(25,0.140121438580103)
(26,0.0467071461933676)
(27,0.0467071461933676)
(28,0.0934142923867352)
(29,0.18682858477347)
(30,0.326950023353573)
(31,0.467071461933676)
(32,0.607192900513779)
(33,0.794021485287249)
(34,1.02755721625409)
(35,1.54133582438113)
(36,2.24194301728164)
(37,3.22279308734236)
(38,4.71742176553013)
(39,7.14619336758524)
};
\addlegendentry{Trace replay}
\addplot [semithick, color2, mark=diamond*, mark size=3, mark repeat=5, mark options={solid}]
table {%
0 26.5397225566276
1 23.784581683315
2 21.1776979766829
3 18.7296901613195
4 16.449484415167
5 14.3446806879868
6 12.4196298633088
7 10.6752196335103
8 9.10924817349513
9 7.71650436348369
10 6.48924398183544
11 5.41781828833861
12 4.49093634924333
13 3.69631011535606
14 3.02112776587093
15 2.45250162109884
16 1.97785148197406
17 1.58522186129025
18 1.26353378675499
19 1.00277704658555
20 0.79415497172443
21 0.630196220912716
22 0.504849954195747
23 0.41358250314009
24 0.353493018313768
25 0.323465015361038
26 0.324368951852329
27 0.359328393583374
28 0.434058862564511
29 0.557284211235614
30 0.741230744206684
31 1.00219317695287
32 1.36116273268146
33 1.8445019664149
34 2.48466417206766
35 3.32118297643655
36 4.40056473420317
37 5.77702578048094
38 7.51205055074549
39 9.68190814089317
};
\addlegendentry{Batch PU and DO}
\addplot [semithick, color4, mark=*, mark size=3, mark repeat=5, mark options={solid}]
coordinates {
(0,22.7822610806292)
(1,19.9407530682612)
(2,17.234742487065)
(3,14.6921601915933)
(4,12.3416948748043)
(5,10.2063166644396)
(6,8.30217818250705)
(7,6.63739660284754)
(8,5.21161679899816)
(9,4.01638961292832)
(10,3.03627436750294)
(11,2.2504742295017)
(12,1.63475485210628)
(13,1.16338795584456)
(14,0.810897256579074)
(15,0.553450490622982)
(16,0.369820138452763)
(17,0.241909682248331)
(18,0.154899493083747)
(19,0.0971008800758625)
(20,0.0596187759993648)
(21,0.0359177483504319)
(22,0.0213694266012798)
(23,0.0128390260925035)
(24,0.00835013242834534)
(25,0.00685410537050683)
(26,0.00812533488845551)
(27,0.0128066371882853)
(28,0.022639827787829)
(29,0.0409338734138926)
(30,0.0733456396264899)
(31,0.129074783539679)
(32,0.222604007409476)
(33,0.376149356929708)
(34,0.623026011383448)
(35,1.0121911525591)
(36,1.61431155444438)
(37,2.52984186654959)
(38,3.89944510233561)
(39,5.92098144339861)
};
\addlegendentry{$M/M/1/K$}
\addplot [semithick, color1, mark=triangle*, mark size=3, mark repeat=5, mark options={solid}]
table {%
0 29.0895588729524
1 26.4329311260719
2 23.8451447837729
3 21.3514055571817
4 18.9658069621969
5 16.6953957567676
6 14.5602280981342
7 12.5768367645624
8 10.7463058726597
9 9.0892336379701
10 7.59857330254442
11 6.27540898299021
12 5.1300397870795
13 4.14891425721751
14 3.31848093580946
15 2.62545939441246
16 2.05087759239384
17 1.57901583894364
18 1.19713576392277
19 0.888433559913704
20 0.6496568770937
21 0.466983228716081
22 0.332552769375874
23 0.237150507908631
24 0.168038074175258
25 0.120879001745428
26 0.0913368241888097
27 0.0788694832016132
28 0.0804956581129866
29 0.0991966695937815
30 0.138766925770536
31 0.202458776465997
32 0.297318979629449
33 0.447198100627704
34 0.672152296701033
35 1.0052471243807
36 1.49364165609653
37 2.22623345367028
38 3.31441549853102
39 4.970403616613
};
\addlegendentry{Pareto}
\addplot [semithick, color4, dashed, mark=o, mark size=3, mark repeat=5, mark options={solid,fill opacity=0}]
table {%
0 18.3067317000447
1 15.9059689085217
2 13.6513595315537
3 11.5623282728973
4 9.65529148469497
5 7.9423460123364
6 6.43025904668895
7 5.11989995361124
8 4.00619350805778
9 3.07859689585548
10 2.32202624753668
11 1.71809794180173
12 1.24651662251863
13 0.88643995765705
14 0.61767637803115
15 0.421617421463706
16 0.281859245734814
17 0.184517282046631
18 0.118275826178204
19 0.0742367565649899
20 0.0456387279470874
21 0.0275132620197868
22 0.0163317286050457
23 0.00968191134438248
24 0.00599838276829621
25 0.00435959631671046
26 0.00435735557586811
27 0.0060408938945956
28 0.00993709854628412
29 0.0171488181927939
30 0.0295328146579798
31 0.0499558874364962
32 0.0826204979160613
33 0.133439144581332
34 0.210420401831461
35 0.324011273423789
36 0.487324473008464
37 0.71617088379643
38 1.02882234414414
39 1.44545201357034
};
\addlegendentry{Skellam}
\end{axis}

\end{tikzpicture}}
  \caption{Effect of the number of stalls and initial bikes on failure rate for the Upper West Side station in the 8-9 AM slot.}
  \label{fig:pareto_case_study}
\end{figure}

We thus consider the effect of using the wrong model on the failure probability, as shown in Fig.~\ref{fig:pareto_case_study}. 
First, we consider the effect of the number of stalls, starting near half capacity. At $K=39$, Fig.~\ref{subfig:n_pareto} gives $0.98\%$ failures in the replay, $0.79\%$ with the batch model, $0.65\%$ with the $M/\text{Par}/1/K$ model, and $0.06\%$ with $M/M/1/K$. 
The closest model varies with initial inventory. In Fig.~\ref{subfig:init_pareto}, at five initial bikes the replay gives $11.12\%$ failures, compared with $10.21\%$ for $M/M/1/K$, $14.34\%$ for the batch model, and $16.70\%$ for the Pareto model. 
We also note that, as the station has less traffic and fewer stalls, individual events count more in the overall failure rate, and it might be harder to model overall, justifying a wide safety margin when rebalancing it, as often proposed in the literature~\cite{o2015data}. 
Yet again, we see here that the classical $M/M/1/K$ model may substantially underestimate failures at the station. The Skellam approximation performs slightly worse than the $M/M/1/K$ model, as it does not take into account the order of events.
On the other hand, the batch model and the Pareto model are closer to the replayed trace, but they tend to overestimate failures, especially when the station is nearly empty, showing how complex station dynamics can be difficult to capture without elaborate modeling.

\subsection{Rebalancing impact}
\label{subsec:rebalancing_impact}
In the following, we discuss how the proposed models can improve rebalancing decisions and operational costs.
A common goal for a bike sharing operator can be to guarantee a maximum failure rate for each station, e.g., $5\%$ of users not being able to pick up or return a bike.
Considering the results in Fig.~\ref{subfig:failure over init bike_8-9}, we can see that the real trace dictates that at least $n_0=22$ bikes should be available at the Murray Hill station at the beginning of the 8-9 AM period to meet the $5\%$ target failure rate. 
Modeling the station by mean of both batch models would lead to a similar requirement of $n_0=20$ bikes, while the $M/M/1/K$ model would suggest that only $n_0=15$ bikes are needed, which is severely deficient. Filling this gap through a system-wide safety margin would significantly reduce the efficiency of rebalancing operations, as the margin cannot be easily targeted to the specific stations that do not follow the $M/M/1/K$ model.

If we move to the 5-6 PM period in Fig.~\ref{subfig:failure over init bike_17-18}, where the major risk is that the station becomes full, the real trace indicates that at most $n_0=65$ bikes should be available at the beginning of the period. In this case, the batch \gls{pu}-only model suggests the same number, while the batch \gls{pu} and \gls{do} model is more conservative and suggests $n_0=61$ bikes. 
On the other hand, the $M/M/1/K$ model underestimates the risk of the station becoming full and suggests at most $n_0=67$ bikes, which is again inadequate to guarantee the target system performance, although closer to the real trace.
However, it is worth nothing that renting failures at empty stations can be considered more critical than returning failures at full stations, as the former can lead to users abandoning the system and losing trust in its reliability.

A similar trend can be observed for the Upper West Side station in Fig.~\ref{subfig:init_pareto}, where the real trace indicates at least $n_0=12$ to be available at the station, the batch model points to the same number, the Pareto model is very close with $n_0=13$, while the $M/M/1/K$ model would suggest that only $n_0=9$ bikes are needed. 

The two use cases above show that the $M/M/1/K$ model, widely used in the literature, can lead to a significant underestimation of the risk of user failures. 
For a system operator to meet the failure rate targets, this can lead to the need of wide safety margins applied uniformly across the system.
This can be costly, as it may require a larger fleet of bikes and more frequent rebalancing operations, which are expensive and environmentally unfriendly.
On the other hand, by modeling the outlier stations we identified using statistical tests with the proposed batch and Pareto models, we can obtain a more accurate estimate of the risk of user failures.
This allows margins to be set more appropriately, allowing for more efficient rebalancing strategies and potentially reducing operational costs while maintaining service quality.

\section{Conclusions and Future Work}
\label{sec:conclusions}

In this paper, we presented two new models for bike sharing station traffic, considering a more realistic distribution of arrivals. While the classical $M/M/1/K$ model works for the majority of stations, a significant minority of stations exhibit traffic patterns that deviate from the independent Poisson assumption, particularly during peak hours; and we identified these stations using statistical tests.
This trend is not modeled in current rebalancing algorithms and, as we showed using trace-based simulations, not considering it may lead to severely underestimating the risk of system failures. The new batch arrival model is easily computable, as it requires a slight modification to the \gls{ctmc} representing the station.

We also consider the last few stations, whose traffic patterns have a long tail and a self-similar behavior, and attempt to model them using a Pareto distribution for inter-request times. This is a more complex model, which is often used to capture bursty behavior in computer networks, and our statistical tests seem to show that it matches their behavior. However, when analyzing such a station, we observe that neither the batch arrival nor the Pareto model are fully able to capture the risk of not satisfying user demand, requiring further study.

Future work on this subject may focus on adapting current rebalancing algorithms to account for more complex demand patterns, including batch pick-ups and drop-offs, as well as to investigate how multimodal travel, commercial activity, leisure trips, and group travel contribute to clustered demand. Their effects are difficult to separate with the available data, and understanding their relative roles could help explain why usage patterns differ across stations and times of day.

\bibliographystyle{IEEEtran}
\bibliography{cas-refs}

\end{document}